\documentclass[aps,prd,twocolumn,nofootinbib,floatfix]{revtex4-2}
\usepackage{amsmath,amssymb,bm}
\usepackage{graphicx}
\usepackage{microtype}
\usepackage[colorlinks=true,citecolor=blue!55!black,linkcolor=blue!55!black,urlcolor=blue!55!black]{hyperref}
\usepackage{xcolor}
\usepackage{orcidlink}
\newcommand{\Omr}{\Omega_r}
\newcommand{\Omp}{\Omega_\phi}
\newcommand{\Omrg}{\Omega_{r,g}}
\newcommand{\Omphig}{\Omega_{\phi,g}}
\newcommand{\Ompsig}{\Omega_{p,g}}
\newcommand{\Pg}{P_g}
\newcommand{\sigp}{\sigma_\parallel}
\newcommand{\Ord}{\mathcal{O}}
\newcommand{\dd}{\mathrm{d}}
\newcommand{\avg}[1]{\left\langle #1\right\rangle}

\begin{document}

\title{Eccentric spinning-particle dynamics in the Cardoso--Hernquist spacetime}

\author{Banibrata Sarkar\,\orcidlink{0009-0002-0492-4297}}
\email{banibratasarkar1999@gmail.com}
\affiliation{Relativity and Cosmology Research Centre, Department of Physics,
Jadavpur University, Kolkata 700032, India}

\date{\today}

\begin{abstract}
Accurate modeling of extreme-mass-ratio inspirals (EMRIs) must include the spin of the secondary and, possibly, matter around the central black hole. How this matter changes the effect of the spin on
eccentric orbits remains largely unexplored. We determine the conservative dynamics of a spinning small body on an eccentric orbit around a black hole in a Cardoso--Hernquist halo,
using the Mathisson--Papapetrou--Dixon equations to first order in the spin and
the halo compactness, including their coupling. This
coupling describes how the halo changes the force that curvature exerts on a
spinning body and cannot be captured by separate spin and halo calculations.
We give closed-form expressions for how the halo and this coupling shift the
separatrix between bound and plunging orbits. Piovano
[\href{https://doi.org/10.1103/jzbw-m1cp}{Phys. Rev. D 113, 064024 (2026)}]
showed that labeling orbits at fixed eccentricity keeps the spin corrections finite near the
separatrix of a Kerr black hole. We show that a halo breaks this property and
construct a labeling that keeps the relative corrections to the periastron
advance finite. The main effect of the halo on orbits deep inside it is a
common redshift of all orbital frequencies. This redshift mimics a heavier
black hole. The periastron advance depends only on a ratio of frequencies and
therefore cancels this redshift. What remains of the halo effect is its much
weaker local signature. These results provide ingredients for gravitational-wave
models that include both the spin of the small body and its environment. 
\end{abstract}

\maketitle

\section{Introduction}
\label{sec:intro}

Space-based gravitational-wave observatories such as the Laser Interferometer
Space Antenna (LISA)~\cite{AmaroSeoane2017,Colpi2024}, TianQin~\cite{Luo2016},
and Taiji~\cite{HuWu2017} will open the millihertz band to sources that are
inaccessible from the ground. Among the most distinctive are
extreme-mass-ratio inspirals (EMRIs), in which a compact stellar-mass object,
the secondary, spirals into the massive black hole at the center of a
galaxy~\cite{Babak2017,AmaroSeoane2023}. Because the mass ratio is so small,
the secondary completes a very large number of orbits in the strong-field
region while remaining in band for years, so the signal can deliver precise
source parameters, stringent tests of general relativity, and information on
the environment of the binary~\cite{Babak2017,Gair2013,Barausse2014}.

Exploiting such signals requires waveform models whose phase error stays small
over the whole inspiral~\cite{Afshordi2025}, because over so many orbits even a
small error in the orbital dynamics accumulates into a large phase error.
Black-hole perturbation theory organizes the problem as a two-timescale
expansion in the mass ratio $q=\mu/M$, where $\mu$ and $M$ are the masses of
the secondary and the central black
hole~\cite{BarackPound2019,HindererFlanagan2008}. The expansion separates the
fast orbital motion from the slow evolution driven by radiation reaction. At
leading order the secondary follows a geodesic of the background spacetime,
and the dissipative first-order self-force slowly changes the parameters of
that geodesic, so that over many orbits the secondary drifts adiabatically
from one geodesic to the next. This adiabatic description is insufficient on
its own: the first post-adiabatic corrections are needed to avoid biased
inference~\cite{Burke2024}.

The first post-adiabatic corrections include the conservative first-order and
dissipative second-order self-force, together with the spin of the
secondary~\cite{Wardell2023,MathewsPound2025}. The spin enters at this order
because, for a compact body, it scales as the square of the mass: a spin of
magnitude $S=\chi\mu^2$ is $S/(\mu M)=q\chi$ in units of $\mu M$.
Spin--curvature effects are therefore suppressed by one power of $q$ relative
to geodesic motion, like the conservative first-order self-force, and so
belong to the post-adiabatic hierarchy rather than forming an independent
small parameter (Sec.~\ref{sec:mpd}).

At pole--dipole order a spinning body obeys the
Mathisson--Papapetrou--Dixon (MPD)
equations~\cite{Mathisson1937,Papapetrou1951,Dixon1970}, closed by a spin
supplementary condition~\cite{Tulczyjew1959}. The spin modifies both the
gravitational-wave fluxes~\cite{Akcay2020,SkoupyEtAl2023,Grant2025,CuiHan2026}
and, through a spin--curvature force, the conservative orbital dynamics. In
Kerr spacetime the conservative problem is now well developed, from
high-precision bound orbits~\cite{DrummondHughes2022} and Hamilton--Jacobi
solvers~\cite{Witzany2019,PiovanoEtAl2025} to closed-form analytic
solutions~\cite{SkoupyWitzany2025,Piovano2026}. These ingredients already feed
inspiral and waveform
models~\cite{DrummondEtAl2024,SkoupyPiovanoWitzany2025,Skoupy2026,MathewsEtAl2026}.
In spherically symmetric spacetimes the linear-in-spin dynamics reduces to
one-dimensional quadratures~\cite{WitzanyPiovano2024}; this reduction makes
such backgrounds a natural arena for spin effects beyond vacuum.

Vacuum, however, is an idealization. Massive black holes in galactic nuclei
are surrounded by gas, stars, and possibly dark-matter overdensities, which act
on the orbit conservatively, by deforming the geometry, and dissipatively,
through accretion, dynamical friction, and
migration~\cite{KocsisYunesLoeb2011,Barausse2014,Kavanagh2020}. Accumulated
over many cycles, these effects may bias vacuum-based inference or become
measurable themselves~\cite{Barausse2014,CardosoPRL2022}. Newtonian
prescriptions do not always capture them
adequately~\cite{Cardoso2022,Speeney2024,Vicente2025,Ghosh2026}. A convenient
relativistic model is the exact solution of Cardoso
\emph{et al.}~\cite{Cardoso2022} for a nonrotating black hole embedded in an
anisotropic fluid with a Hernquist-like density
profile~\cite{Hernquist1990}, which determines the horizon, the matter, and
the asymptotic clock within a single solution of the Einstein equations.
Because the clock is normalized at infinity, the environmental effect splits
into two well-defined parts: for an orbit deep inside an extended halo, the
leading effect is a uniform redshift that mimics a heavier black hole, and
only a much weaker part reflects the local geometry (Sec.~\ref{sec:metric}).
The same common halo redshift sets the leading shift of both the oscillation
frequency and the damping rate of the black hole's quasinormal modes in
anisotropic Einstein-cluster halos with general double-power-law density
profiles, exactly in the eikonal limit and approximately beyond
it~\cite{Bhowmik2026}.
The geodesics, EMRI fluxes, orbital evolution, and quasinormal modes of this
spacetime have been studied
extensively~\cite{CardosoPRL2022,Destounis2023,Dai2024,Rahman2024,Gliorio2025,Pezzella2025,Macedo2024,HaroonZhu2025},
including the halo-induced shift of the innermost stable circular orbit and its
imprint on disk and hot-spot images~\cite{Macedo2024}, and periodic
zoom--whirl orbits and their gravitational waveforms~\cite{HaroonZhu2025}.
Post-adiabatic and two-parameter frameworks have also begun to treat
environmental and small-mass-ratio corrections
together~\cite{Rahman2026,PolcarWitzany2025}.

Far less is known when the secondary spins. Spinning-particle orbits have been
examined in the Cardoso--Hernquist geometry~\cite{Tan2025}, around a black
hole surrounded by quintessence~\cite{Giri2023}, and, at linear order in the
spin, in the Reissner--Nordstr\"om exterior~\cite{Ciou2025}. A spinning body
moving through a medium also experiences matter-mediated Magnus and lift
forces~\cite{Lui2026}. Because the spin couples to the Riemann tensor and the
environment changes that tensor, a joint expansion in the spin and the halo
compactness contains a mixed sector that encodes the environmental
modification of the spin--curvature interaction~\cite{PolcarWitzany2025}; its
size, structure, and observable signatures remain to be determined. We
therefore ask how the Cardoso--Hernquist deformation modifies the conservative
spin--curvature interaction on eccentric equatorial orbits.

The separatrix between bound and plunging orbits raises a further question.
In vacuum it is traced by homoclinic
orbits~\cite{LevinPerezGiz2009,LevinPerezGiz2008}, is associated with
zoom--whirl behavior~\cite{GlampedakisKennefick2002}, and governs the
transition from inspiral to plunge~\cite{CompereKuchler2022,Kuchler2024}. A
perturbative calculation compares each physical orbit with a reference orbit;
the choice of which reference orbit labels a given physical orbit is the spin
gauge, and it matters near the separatrix. When orbits are labeled by their
turning points, the spin expansion becomes nonuniform there and can produce
divergent perturbative coefficients, because the spin itself moves the
separatrix. Piovano~\cite{Piovano2026} showed that in Kerr spacetime a
fixed-eccentricity spin gauge regularizes these coefficients. An environment
also moves the separatrix~\cite{Das2026}, so it is unclear whether a
relabeling designed for the spin alone still suffices, and how close to the
separatrix a perturbative treatment of the environment remains reliable.

In this paper we study the conservative dynamics of a spinning compact
secondary on eccentric bound orbits in the Cardoso--Hernquist spacetime. We
use the MPD equations with the Tulczyjew--Dixon condition, working to linear
order in the secondary spin and first order in the halo compactness and
retaining their mixed terms. We neglect radiation reaction, other self-force
effects, and direct matter forces to isolate the geometric influence of the
environment on a spinning body. We construct the orbital and spin-precession
frequencies from regularized quadratures, follow the perturbative corrections
toward the separatrix, and illustrate the results for a fiducial orbit.

We obtain three main results. First, we give the environmental and mixed
shifts of the eccentric separatrix, $p_C$ and $p_{CS}$, in closed form for any
weak static, spherically symmetric deformation (Sec.~\ref{sec:shifts}).
Second, the environment breaks the fixed-eccentricity regularization of
Ref.~\cite{Piovano2026}: a relabeling in the spin alone leaves a mixed
coefficient of $\ln K$, with $K=\Omp/\Omr$, that diverges as
$p_C/[\delta\ln^2(1/\delta)]$ in the distance $\delta$ of the orbit label from
the separatrix, whereas a bivariate relabeling that also absorbs the
environmental separatrix shift keeps every coefficient of $\ln K$ bounded
(Sec.~\ref{sec:separatrix}). Third, frequency ratios such as $K$ remove the
common redshift described above and first respond at the local-gradient scale
$C/\alpha$ (Secs.~\ref{sec:circular} and~\ref{sec:results}).

Section~\ref{sec:metric} introduces the background and its expansion in the
halo compactness. Sections~\ref{sec:mpd} and~\ref{sec:quadratures} develop the
linear-in-spin MPD dynamics, the quadratures, and the observables, and
Secs.~\ref{sec:FE} and~\ref{sec:separatrix} treat fixed-eccentricity spin
gauges and the separatrix. Sections~\ref{sec:circular} and~\ref{sec:results}
give the circular limit and results for a fiducial configuration,
Sec.~\ref{sec:comparison} relates this work to recent environmental studies,
and Sec.~\ref{sec:conclusions} concludes. Three appendices contain the
precession tetrad, the turning-point spin solve, and the computational method.

\subsection{Notation and conventions}
\label{sec:notation}
Throughout we use geometric units $G=c=1$ and metric signature $(-,+,+,+)$, and the curvature
conventions of Misner, Thorne, and Wheeler~\cite{MTW1973}. Lengths are measured in units of the central black-hole mass $M$ unless
stated otherwise. Greek indices denote spacetime components, an overdot denotes
differentiation with respect to the proper time of the secondary, and a prime
denotes differentiation with respect to the areal radius. FT, FE1, and FE2
denote the fixed-turning-point, spin-only fixed-eccentricity, and bivariate
fixed-eccentricity labelings of orbits introduced in
Secs.~\ref{sec:quadratures} and~\ref{sec:FE}. The principal symbols are
collected in Table~\ref{tab:notation}.

\section{The Cardoso--Hernquist background}
\label{sec:metric}

\subsection{Metric and matter content}

In Schwarzschild-like coordinates, in which $r$ is the areal radius, the
Cardoso--Hernquist metric~\cite{Cardoso2022} takes the form
\begin{equation}
 \dd s^2=-A(r)\dd t^2+B(r)\dd r^2+r^2\dd\Omega^2,
 \label{eq:metric}
\end{equation}
with
\begin{align}
 A(r)&=\left(1-\frac{2M}{r}\right)e^{\Upsilon(r)},\nonumber\\
 B(r)&=\left(1-\frac{2m(r)}{r}\right)^{-1},\label{eq:AB}\\
 m(r)&=M+M_H\frac{r^2}{(r+a_0)^2}
 \left(1-\frac{2M}{r}\right)^2,\label{eq:massfun}\\
 \Upsilon(r)&=-\pi\sqrt{\frac{M_H}{\xi}}
 +2\sqrt{\frac{M_H}{\xi}}
 \arctan\!\left(\frac{r+a_0-M_H}{\sqrt{M_H\xi}}\right),\nonumber\\
 \xi&=2a_0-M_H+4M.\label{eq:upsilon}
\end{align}

The source is a static anisotropic fluid with vanishing radial pressure, whose
energy density follows from the mass function as
$\rho(r)=m'(r)/(4\pi r^2)$~\cite{Cardoso2022}. Three features of
Eq.~\eqref{eq:massfun} make this background useful as a controlled benchmark
rather than merely a convenient closed form.

First, $m(2M)=M$ and $m'(2M)=0$, so the halo density vanishes at the horizon
and the horizon itself remains at $r=2M$ with unchanged area. The environment
therefore deforms the exterior geometry without modifying the horizon
structure. Second, for $r\gg M$ the mass function reduces to
$m(r)\to M+M_H r^2/(r+a_0)^2$, which is precisely the Hernquist
profile~\cite{Hernquist1990}; the factor $(1-2M/r)^2$ is the relativistic
completion that regularizes the profile in the strong field. Third,
$\Upsilon(r)$ is constructed so that $\Upsilon\to0$ as $r\to\infty$, which
fixes $t$ as the proper time of a static asymptotic observer. This last point
is essential for the interpretation below: without an asymptotically
normalized clock, the split between a common redshift and a local gradient
effect would not be well defined.

The fluid is a phenomenological relativistic completion of a Hernquist
distribution, not a self-consistent collisionless model.
Consequently, compact choices of $a_0$ are useful controlled benchmarks but
should not automatically be identified with a collisionless dark-matter spike.
The fiducial configuration has $C=M_H/a_0=10^{-4}$ and $a_0=10^3M$, and
every configuration considered has $C\le10^{-2}$ and $a_0\ge30M$, well inside
the regime in which the fluid description is regular; Sec.~\ref{sec:validity}
delimits where the first-order perturbative treatment remains controlled.

\subsection{Expansion in the halo compactness}

We introduce the dimensionless compactness and scale-length parameters
\begin{equation}
 C\equiv\frac{M_H}{a_0},\qquad \alpha\equiv\frac{a_0}{M},
 \label{eq:parameters}
\end{equation}
set $M=1$ in intermediate expressions, and retain first order in $C$. The
metric functions become
\begin{align}
 A&=A_0+C A_C,& A_0&=1-\frac{2}{r},
 & A_C&=-\frac{2\alpha A_0}{r+\alpha},\label{eq:Aexp}\\
 B&=B_0+C B_C,& B_0&=A_0^{-1},
 & B_C&=\frac{2\alpha r}{(r+\alpha)^2}.
 \label{eq:Bexp}
\end{align}

The near-zone hierarchy follows directly from
Eqs.~\eqref{eq:Aexp} and~\eqref{eq:Bexp}. For $\alpha\gg r$,
\begin{equation}
 \frac{A_C}{A_0}=-2+\Ord(r/\alpha),
 \qquad
 B_C=\Ord(r/\alpha).
 \label{eq:nearzone}
\end{equation}
The leading near-zone effect of the environment is therefore a
\emph{constant} multiplicative shift of the lapse, i.e., a uniform redshift
between the local orbit and the asymptotic clock, with no accompanying change
in the spatial geometry at the same order. Any curvature-sensitive
environmental information---anything that changes the \emph{shape} of the
orbit rather than the rate at which a distant observer sees it traced
out---begins one order lower, at $C/\alpha=MM_H/a_0^2$. This is precisely
the hierarchy that motivates using dimensionless frequency ratios as
environmental diagnostics: they are blind to the large common factor and
sensitive to the small local one.

\begin{table}[tb]
\caption{Notation used throughout. Indices $\alpha,\beta,\mu,\nu$ are
spacetime indices; the scalar $\alpha$ of Eq.~\eqref{eq:parameters} is always
written without indices and appears only in scalar expressions.}
\label{tab:notation}
\begin{ruledtabular}
\begin{tabular}{ll}
Symbol & Meaning \\
\hline
$M,\ \mu$ & primary and secondary masses\\
$q=\mu/M$ & mass ratio\\
$M_H,\ a_0$ & halo mass and Hernquist scale length\\
$C=M_H/a_0$ & environmental compactness\\
$\alpha=a_0/M$ & scale length in units of $M$\\
$A,B$ & metric functions $-g_{tt}$ and $g_{rr}$\\
$S^{\mu\nu},S^\mu$ & spin tensor and TD spin vector\\
$\chi=S/\mu^2$ & dimensionless secondary spin\\
$\beta$ & spin--orbit inclination angle\\
$\sigp=q\chi\cos\beta$ & signed aligned spin\\
$E,L$ & spin-corrected Killing integrals\\
$E_g,L_g$ & their reference-geodesic values\\
$p,e$ & semi-latus rectum and eccentricity\\
$\zeta$ & Darwin relativistic anomaly, Eq.~\eqref{eq:darwin}\\
$r_3,\ g$ & inner radial root; gap $g=r_p-r_3$\\
$\delta$ & label distance $p-(6+2e)$\\
FT, FE1, FE2 & orbital labelings, Secs.~\ref{sec:quadratures}, \ref{sec:FE}\\
$p_C,\ p_S,\ p_{CS}$ & separatrix shifts, Eq.~\eqref{eq:psep}\\
$\mathcal R$ & radial potential $\dot r^2$, Eq.~\eqref{eq:radial}\\
$\Omr,\Omp$ & radial and azimuthal orbital frequencies\\
$\Omrg,\Omphig$ & reference-geodesic frequencies\\
$\Ompsig$ & reference-geodesic precession frequency\\
$K=\Omp/\Omr$ & orbital frequency ratio\\
$\Pg=\Ompsig/\Omrg$ & precession ratio\\
$U=\avg{\dd t/\dd\tau}$ & orbit-averaged redshift\\
\end{tabular}
\end{ruledtabular}
\end{table}

\section{Mathisson--Papapetrou--Dixon dynamics}
\label{sec:mpd}

\subsection{Pole--dipole equations and the Tulczyjew--Dixon centroid}
\label{sec:mpd_full}

A spinning compact secondary does not follow a geodesic even when radiation
reaction and external matter forces are neglected: its internal angular
momentum couples to the tidal field of the primary, and the resulting force
displaces the worldline at first order in the spin. At pole--dipole order,
the covariant momentum $P^\mu$ and antisymmetric spin tensor $S^{\mu\nu}$
obey the MPD equations~\cite{Mathisson1937,Papapetrou1951,Dixon1970}
\begin{align}
 \frac{D P^\mu}{\dd\tau}
 &=-\frac{1}{2}R^\mu{}_{\nu\alpha\beta}
 u^\nu S^{\alpha\beta},
 \label{eq:mpd_force}\\
 \frac{D S^{\mu\nu}}{\dd\tau}
 &=P^\mu u^\nu-P^\nu u^\mu,
 \label{eq:mpd_spin}
\end{align}
where $u^\mu=\dd z^\mu/\dd\tau$ is the unit tangent to the representative
worldline, $u^\mu u_\mu=-1$, and $D/\dd\tau=u^\alpha\nabla_\alpha$.
Equation~\eqref{eq:mpd_force} makes the spin--curvature force explicit: even
in a static background, the dipole moment couples locally to the Riemann
tensor. It is exactly this coupling whose environmental modification we track
through the mixed $C\sigp$ terms.

Equations~\eqref{eq:mpd_force} and~\eqref{eq:mpd_spin} do not by themselves
select which worldline inside the extended body is to represent its center;
different choices differ by displacements of order $S/\mu$. We impose the
Tulczyjew--Dixon (TD) spin supplementary condition
(SSC)~\cite{Tulczyjew1959,Dixon1970},
\begin{equation}
 S^{\mu\nu}P_\nu=0,
 \label{eq:tdssc}
\end{equation}
which fixes the centroid to be the one measured in the zero-three-momentum
frame. This is a choice of \emph{worldline}, and should be distinguished
carefully from the fixed-turning-point and fixed-eccentricity
\emph{orbital-label} choices introduced in Secs.~\ref{sec:quadratures}
and~\ref{sec:FE}: the former changes which point in the body is being tracked,
the latter only changes which reference geodesic a given physical orbit is
compared against. Under the TD condition the dynamical mass and spin
magnitude,
\begin{equation}
 \mu^2\equiv-P_\mu P^\mu,
 \qquad
 S^2\equiv\frac{1}{2}S_{\mu\nu}S^{\mu\nu},
 \label{eq:muSconst}
\end{equation}
are conserved at pole--dipole order.

For proper-time parametrization the TD condition also gives the exact
momentum--velocity relation~\cite{Semerak1999}
\begin{equation}
 u^\mu=\frac{\mathfrak m}{\mu^2}
 \left[
 P^\mu+
 \frac{2S^{\mu\nu}R_{\nu\rho\alpha\beta}P^\rho S^{\alpha\beta}}
 {4\mu^2+R_{\gamma\delta\kappa\lambda}
 S^{\gamma\delta}S^{\kappa\lambda}}
 \right],
 \label{eq:velocity_momentum}
\end{equation}
where $\mathfrak m\equiv-P_\mu u^\mu$ is the mass measured in the instantaneous
rest frame. The correction in brackets is quadratic in spin, and
$\mathfrak m=\mu+\Ord(S^2)$. Hence
\begin{equation}
 P^\mu=\mu u^\mu+\Ord(S^2),
 \qquad
 \frac{D S^{\mu\nu}}{\dd\tau}=\Ord(S^2).
 \label{eq:linear_parallel}
\end{equation}
At the order retained here, momentum and velocity are parallel and the spin is
parallel transported along the reference orbit. This is what permits the
precession phase to be constructed from a parallel-propagated tetrad in
Sec.~\ref{sec:precession}, and it is the technical origin of the separate
order counting used there.

\subsection{Spin vector and Killing integrals}
\label{sec:spin_killing}

It is convenient to replace the spin tensor by the TD spin four-vector. With
$\epsilon_{tr\theta\phi}=+\sqrt{-g}$ we define
\begin{equation}
 S^\mu=-\frac{1}{2\mu}\epsilon^{\mu\nu\rho\sigma}
 P_\nu S_{\rho\sigma},
 \qquad
 S^\mu P_\mu=0,
 \label{eq:spinvector}
\end{equation}
with inverse
\begin{equation}
 S^{\mu\nu}=\frac{1}{\mu}
 \epsilon^{\mu\nu\rho\sigma}P_\rho S_\sigma.
 \label{eq:spinvector_inverse}
\end{equation}
For the equatorial configurations considered below, $S_\parallel$ denotes the
component normal to the orbital plane. We use the signed dimensionless
combination
\begin{equation}
 \sigp\equiv\frac{S_\parallel}{\mu M}=q\chi\cos\beta,
 \qquad q\equiv\frac{\mu}{M},
 \label{eq:sigma}
\end{equation}
where $\chi=S/\mu^2\le1$ for a Kerr secondary and $\beta$ is the angle between
the spin and the prograde orbital angular momentum. Positive $\sigp$ therefore
denotes aligned spin. Because $\sigp=\Ord(q)$ for a compact secondary,
dipolar spin--curvature effects sit squarely within the post-geodesic EMRI
hierarchy rather than being an independent small parameter.

Every Killing vector $\xi^\mu$ of the background generates the pole--dipole
constant
\begin{equation}
 \mathcal C_\xi=P_\mu\xi^\mu
 -\frac{1}{2}S^{\mu\nu}\nabla_\nu\xi_\mu ,
 \label{eq:killing_constant}
\end{equation}
in which the second term is the explicit spin contribution. For the stationary
and axial Killing fields we define the corresponding specific integrals
\begin{equation}
 E\equiv-\frac{\mathcal C_{\partial_t}}{\mu},
 \qquad
 L\equiv\frac{\mathcal C_{\partial_\phi}}{\mu}.
 \label{eq:ELdef}
\end{equation}
The $E$ and $L$ used below are therefore the spin-corrected Killing integrals,
not geodesic constants inserted by analogy. Keeping this distinction is
important for the order counting of Sec.~\ref{sec:precession}.

\subsection{Linear-spin reduction and the bivariate hierarchy}
\label{sec:linear_spin}

We now truncate the pole--dipole system at first order in the secondary spin.
Fixing the sign convention by requiring
$M\Omp=x^{-3/2}-\tfrac{3}{2}\sigp x^{-3}$ for a circular Schwarzschild orbit
of radius $x=r/M$, the aligned-spin first integrals in the metric
\eqref{eq:metric} are~\cite{WitzanyPiovano2024}
\begin{align}
 \mathcal R\equiv\dot r^2
 ={}&\frac{1}{B}\left(-1+\frac{E^2}{A}-\frac{L^2}{r^2}\right)
 \nonumber\\
 &+\sigp \frac{EL(2A-rA')}{(AB)^{3/2}r^2},\label{eq:radial}\\
 \dot t={}&\frac{E}{A}-\sigp \frac{LA'}{2Ar\sqrt{AB}},\label{eq:tdot}\\
 \dot\phi={}&\frac{L}{r^2}-\sigp \frac{E}{r^2\sqrt{AB}}.
 \label{eq:phidot}
\end{align}
Here and below $\mathcal R$ denotes the radial potential, to avoid confusion
with the Riemann tensor. Equivalent linear-in-spin systems for spherically
symmetric backgrounds appear in Ref.~\cite{WitzanyPiovano2024}, which adopts a
different orientation for the dual spin vector. We do not import that system.
Equations~\eqref{eq:radial}--\eqref{eq:phidot} are derived here from the
Killing constants \eqref{eq:killing_constant} together with
$u^\mu u_\mu=-1$, and their overall spin orientation is fixed by the circular
Schwarzschild limit quoted above, so the convention is settled internally
rather than by comparison.

The two independent perturbative parameters generate an unavoidable product
term. The background curvature may be written schematically as
\begin{equation}
 R^\mu{}_{\nu\alpha\beta}
 =R^{(0)\mu}{}_{\nu\alpha\beta}
 +C\,\delta R^\mu{}_{\nu\alpha\beta}+\Ord(C^2),
 \label{eq:riemann_expand}
\end{equation}
while the MPD force is linear in $S^{\alpha\beta}$. Consequently the
spin--curvature force itself has the hierarchy
\begin{equation}
 F^\mu_{\rm MPD}
 =\sigp F^\mu_{S}+C\sigp F^\mu_{CS}
 +\Ord(\sigp^2,C^2\sigp),
 \label{eq:force_hierarchy}
\end{equation}
where $F^\mu_{CS}$ is the environmental modification of the dipolar
spin--curvature interaction. Any observable is therefore organized as
\begin{equation}
 X=X_0+CX_C+\sigp X_S
 +C\sigp X_{CS}+\Ord(C^2,\sigp^2).
 \label{eq:bivariate_hierarchy}
\end{equation}
The mixed coefficient $X_{CS}$ cannot in general be reconstructed by adding
a spinless environmental shift to a vacuum spin correction, because the
environment changes the curvature that the spin couples to, not merely the
orbit on which the coupling is evaluated.

The pole--dipole truncation is consistent with the EMRI scaling used here. At
the next multipolar order the force contains curvature-gradient terms of the
schematic form $J\nabla R$. For a spin-induced quadrupole of a compact
secondary, $J\sim S^2/\mu$, so its acceleration relative to the geodesic scale
is $\Ord(q^2\chi^2)$, whereas the dipolar spin--curvature force retained here
is $\Ord(q\chi)$. Quadrupolar structure is therefore beyond the
linear-in-spin, linear-in-$q$ sector isolated in this paper.

\subsection{Spin-precession phase in a general spherical metric}
\label{sec:precession}

For a generically oriented spin, let $\psi_g$ be the rotation that converts a
convenient orthonormal pair in the orbital plane into a parallel-propagated
pair along the $C$-dependent reference geodesic. Restricting the transport to
that geodesic is part of the linear-spin approximation rather than an
additional dynamical assumption, and the reason is a simple amplitude
counting. Under the TD condition the spin is parallel transported at the
retained order (Sec.~\ref{sec:mpd_full}), and the perpendicular component
enters a linear-spin observable as
\begin{equation}
 S_\perp e^{i\psi}
 =S_\perp e^{i\psi_g}
  \left[1+i\sigp\,\delta\psi_S+\cdots\right]
 =S_\perp e^{i\psi_g}+\Ord(S^2).
 \label{eq:precession_order}
\end{equation}
An $\Ord(\sigp)$ correction to the transport phase would multiply an amplitude
that is already $\Ord(S_\perp)$, and so first contributes at quadratic order in
spin. By contrast, the environmental change of the geodesic phase must be
retained, since $CS_\perp$ belongs to the mixed environment--spin order. This
is the same order assignment used in other linear-spin constructions in which
the spin is parallel transported on the reference
geodesic~\cite{WitzanyPiovano2024,Piovano2026}.

A direct reconstruction of the tetrad (Appendix~\ref{app:tetrad}) gives
\begin{equation}
 \dot\psi_g=
 \frac{E_gL_g}{\sqrt{AB}\,(L_g^2+r^2)}.
 \label{eq:psidot}
\end{equation}
The factor $1/\sqrt{AB}$ is immaterial in Schwarzschild, where $AB=1$, but is
essential in a generic environment, and it has a clear physical rationale.
Consider rescaling the lapse by a constant, $A\to\lambda A$. This is a pure
relabeling of the asymptotic clock and leaves the local geometry isometric, so
the accumulated precession angle per radial cycle must be unchanged. Without
the $1/\sqrt{AB}$ factor, however, the rescaling $E_g\to\sqrt\lambda E_g$
would change the predicted angle. Equation~\eqref{eq:psidot} is covariant
under this rescaling, and direct parallel transport in the exact Cardoso
metric confirms it (Appendix~\ref{app:tetrad}).

Accordingly, throughout this paper $\psi_g$, $\Ompsig$, and $\Pg$ contain only
$\Ord(1)$ and $\Ord(C)$ pieces. We do not obtain spin coefficients by
substituting the spin-shifted $E$, $L$, or radial motion into the geodesic
transport formula, because doing so would select only one part of a
higher-order transport problem---the part arising from the shifted orbit, but
not the part arising from the shifted transport equation itself---and the
result would not be a complete linear-spin correction to the transport phase.

\section{Eccentric quadratures and observables}
\label{sec:quadratures}

\subsection{Orbital labels and the turning-point solve}

We first label an orbit by its physical areal turning points,
\begin{equation}
 r_p=\frac{p}{1+e},\qquad r_a=\frac{p}{1-e},
 \label{eq:turning}
\end{equation}
which defines the fixed-turning-point (FT) spin gauge. At zero secondary spin
the two root conditions yield, for any static spherical $A(r)$,
\begin{align}
 E_g^2&=\frac{A_pA_a(r_a^2-r_p^2)}{A_pr_a^2-A_ar_p^2},\label{eq:Eg}\\
 L_g^2&=\frac{r_p^2r_a^2(A_a-A_p)}{A_pr_a^2-A_ar_p^2},
 \label{eq:Lg}
\end{align}
where $A_p=A(r_p)$ and $A_a=A(r_a)$. Writing $u=E^2=u_g+\sigp u_s$ and
$v=L^2=v_g+\sigp v_s$, the two spin corrections follow from a $2\times2$
linear system obtained by evaluating Eq.~\eqref{eq:radial} at $r_p$ and $r_a$
(Appendix~\ref{app:roots}). Every entry of that system is itself expanded in
$C$, so the $C\sigp$ parts of $E$ and $L$ follow from the same solve.

\subsection{Regularization and the radial-cycle integrals}

Both turning points are square-root branch points of $\sqrt{\mathcal R}$. We
regularize them with the Darwin relativistic anomaly $\zeta$,
\begin{equation}
 r(\zeta)=\frac{p}{1+e\cos\zeta},\qquad 0\leq\zeta\leq\pi,
 \label{eq:darwin}
\end{equation}
which maps periapsis and apoapsis to $\zeta=0$ and $\zeta=\pi$ and cancels the
inverse-square-root singularity against the vanishing Jacobian
$r_\zeta=\dd r/\dd\zeta$. Writing
$\mathcal R=(r-r_p)(r_a-r)\,\mathcal G(r)$ with $\mathcal G$ smooth and
positive on the bound range, the two factors of $\sin\zeta$ cancel
identically,
\begin{equation}
 \frac{r_\zeta}{\sqrt{\mathcal R}}
 =\frac{\sqrt{1-e^2}}{(1+e\cos\zeta)\sqrt{\mathcal G(r(\zeta))}} ,
 \label{eq:regularized}
\end{equation}
and the right-hand side is analytic on the closed interval
(Appendix~\ref{app:numerics} describes its evaluation). The spin-corrected radial-cycle integrals are
\begin{align}
 \mathcal T_r&=2\int_0^\pi\frac{r_\zeta}{\sqrt{\mathcal R}}\dd\zeta,
 \qquad
 T_r=2\int_0^\pi\frac{r_\zeta\dot t}{\sqrt{\mathcal R}}\dd\zeta,\label{eq:periods}\\
 \Delta\phi&=2\int_0^\pi\frac{r_\zeta\dot\phi}{\sqrt{\mathcal R}}\dd\zeta,
 \label{eq:angles}
\end{align}
from which
\begin{equation}
 \Omr=\frac{2\pi}{T_r},\qquad
 \Omp=\frac{\Delta\phi}{T_r},\qquad
 U\equiv\avg{\frac{\dd t}{\dd\tau}}=\frac{T_r}{\mathcal T_r}.
 \label{eq:frequencies}
\end{equation}
The orbital frequency ratio
\begin{equation}
 K\equiv\frac{\Omp}{\Omr}=\frac{\Delta\phi}{2\pi}
 \label{eq:Kratio}
\end{equation}
therefore carries the full $1$, $C$, $\sigp$, and $C\sigp$ content retained in
the MPD orbital dynamics, and the periastron advance is $2\pi(K-1)$.

\subsection{Precession sector and observables}

For the spin orientation we instead use the reference-geodesic radial
potential
\begin{equation}
 \mathcal R_g=\frac{1}{B}\left(-1+\frac{E_g^2}{A}-\frac{L_g^2}{r^2}\right),
 \quad
 \dot t_g=\frac{E_g}{A},\quad
 \dot\phi_g=\frac{L_g}{r^2},
 \label{eq:geodesic_radial}
\end{equation}
and define
\begin{align}
 T_{r,g}&=2\int_0^\pi\frac{r_\zeta\dot t_g}{\sqrt{\mathcal R_g}}\dd\zeta,
 \qquad
 \Delta\phi_g=2\int_0^\pi\frac{r_\zeta\dot\phi_g}{\sqrt{\mathcal R_g}}\dd\zeta,
 \nonumber\\
 \Delta\psi_g&=2\int_0^\pi\frac{r_\zeta\dot\psi_g}{\sqrt{\mathcal R_g}}\dd\zeta.
 \label{eq:geodesic_angles}
\end{align}
The corresponding environmental geodesic frequencies are
\begin{equation}
 \Omrg=\frac{2\pi}{T_{r,g}},\qquad
 \Omphig=\frac{\Delta\phi_g}{T_{r,g}},\qquad
 \Ompsig=\frac{\Delta\psi_g}{T_{r,g}},
 \label{eq:geodesic_frequencies}
\end{equation}
with the clock-independent precession ratio
\begin{equation}
 \Pg\equiv\frac{\Ompsig}{\Omrg}=\frac{\Delta\psi_g}{2\pi}.
 \label{eq:ratios}
\end{equation}

Both $K$ and $\Pg$ remove a common time normalization, whereas $U$ retains the
complementary clock information familiar from redshift
invariants~\cite{Detweiler2008,BarackSago2011,LeTiec2015}. The essential
difference between the two ratios is that only $K$ is assigned $\sigp$ and
$C\sigp$ coefficients in a linear-spin orbital calculation; by the argument of
Sec.~\ref{sec:precession}, $\Pg=P_g^{(0)}+CP_g^{(C)}+\Ord(C^2)$ is the
complete precession quantity available at this order.

\subsection{Harmonic locations}

The conservative orbital harmonics measured at infinity are
\begin{equation}
 f_{mn0}=\frac{m\Omp+n\Omr}{2\pi M}.
 \label{eq:harmonics}
\end{equation}
For a precession sideband with $k\ne0$, whose amplitude is itself
$\Ord(S_\perp)$, the frequency entering a strictly linear-spin waveform is
instead built from the reference-geodesic frequencies,
\begin{equation}
 f^{\rm sb}_{mnk}=\frac{m\Omphig+n\Omrg+k\Ompsig}{2\pi M}.
 \label{eq:sideband_frequency}
\end{equation}
Using an $\Ord(\sigp)$ shift of the carrier or precession phase in
Eq.~\eqref{eq:sideband_frequency} would change the sideband contribution only
at $\Ord(S^2)$. We therefore report only the background and environmental
shifts for the $k\ne0$ example below; sideband \emph{amplitudes} require a
waveform source and are not calculated here.

\section{Fixed-eccentricity spin gauges}
\label{sec:FE}

\subsection{Need for a relabeling}

The FT labels of Eq.~\eqref{eq:turning} are intuitive away from the
separatrix, but they degrade near it. As the bound orbit approaches the
separatrix, the geodesic inner root $r_3$ merges with periapsis, while $r_p$
and $r_a$ remain well separated. The turning-point system of
Appendix~\ref{app:roots} therefore stays well conditioned throughout this
limit; what fails is the uniformity of the expansion itself. Once the
linear-in-spin displacement of the inner root ceases to be small compared with
the gap $g=r_p-r_3$, the radial-cycle integrals
of Eqs.~\eqref{eq:periods} and~\eqref{eq:angles} no longer admit a uniform
expansion in $\sigp$, because the near-coincident roots make
$\sqrt{\mathcal R}$ nonanalytic in the spin perturbation near periapsis. The
FT spin coefficients then grow without bound, and the environmental
displacement of the inner root does the same to the FT environmental
coefficients. These divergences are an artifact of labeling orbits by their turning points; the invariant frequencies of any given physical orbit remain finite.
Within the family of gauges considered in Ref.~\cite{Piovano2026}, the
fixed-eccentricity choice was shown to be the one whose spin corrections stay
finite in this limit in Kerr, and its relabeling tends to the spin-induced
shift of the separatrix. We first formulate the same local map for static
spherical backgrounds whose bound radial potential has smoothly varying
periapsis, apoapsis, and inner root, and whose denominator in
Eq.~\eqref{eq:dpFE} stays nonzero; in Schwarzschild this holds up to and
including the separatrix, where the denominator equals $(3+e)/(1+e)^2$. We then
extend the map to absorb the environmental displacement of the separatrix as
well. Throughout, $\delta\equiv p-(6+2e)$ measures the distance of the label
from the Schwarzschild separatrix.

\subsection{Spin-only relabeling}

Let 
\begin{equation}
 r_3=r_{30}+C r_{3C},\qquad
 \delta r_3^{\rm FT}=d_0+C d_C
 \label{eq:r3exp}
\end{equation}
denote the geodesic inner root and its FT linear-spin displacement, both
obtained by implicit differentiation of $\mathcal R(r_3)=0$. Relabel the
reference geodesic so that the orbit carrying the FE1 label $p$ is the one whose
fixed-turning-point label is
\begin{equation}
 p_{\rm FT}=p+\sigp(\delta p_0+C\delta p_C).
 \label{eq:pFE}
\end{equation}
Requiring the periapsis and the inner root to undergo the same displacement,
so that the gap obeys
\begin{equation}
 g(p_{\rm FT};C,\sigp)=g(p;C,0),
 \label{eq:FE1gap}
\end{equation}
gives the compact mapping
\begin{equation}
 \delta p=\frac{\delta r_3^{\rm FT}}
 {(1+e)^{-1}-\partial_p r_3}.
 \label{eq:dpFE}
\end{equation}
The direction of this relabeling must be stated explicitly, because the two
possible conventions differ in the sign of the transferred term. We use the
active convention already fixed by Eq.~\eqref{eq:pFE}: at a given reference
label $p$, FE1 designates the physical orbit whose FT label is
$p_{\rm FT}$. Expanding the same observable in both gauges,
\begin{align}
 &X_0(p)+\sigp X_S^{\rm FE}(p)
 =X^{\rm FT}\!\left(p+\sigp\delta p\right)\nonumber\\
 &\quad=X_0(p)+\sigp\left[X_S^{\rm FT}(p)
 +\delta p\,\partial_pX_0(p)\right],
 \label{eq:FEconvention}
\end{align}
so that for any smooth observable $X$ expanded as in Eq.~\eqref{eq:bivariate_hierarchy},
\begin{align}
 X_S^{\rm FE}&=X_S^{\rm FT}+\delta p_0\partial_pX_0,\label{eq:FEpure}\\
 X_{CS}^{\rm FE1}&=X_{CS}^{\rm FT}+\delta p_0\,\partial_pX_C\nonumber\\
 &\quad+\delta p_C\,\partial_pX_0.\label{eq:FEmixed}
\end{align}
We refer to Eqs.~\eqref{eq:pFE}--\eqref{eq:FEmixed} as the spin-only gauge
FE1. The opposite, passive reading---same physical orbit, new numerical
label---would reverse these signs and is not the convention used here. That
choice is fixed by the requirement that the mapping regularize: with
Eq.~\eqref{eq:FEpure} the magnitude of the coefficient of $\sigp$ in $\ln K$ at
$e=0.4$ falls from $8.2\times10^{-2}$ to $4.0\times10^{-2}$ between $\delta=3M$
and $0.03M$, whereas the reversed sign would raise it from $3.4\times10^{-1}$
to $1.8\times10^{1}$.

This is a relabeling of the reference orbit, not a change of the
Tulczyjew--Dixon centroid: no physical worldline is moved. Evaluated at
the same physical orbit, FT and FE1 predict identical invariant frequencies
once Eqs.~\eqref{eq:pFE}--\eqref{eq:FEmixed} are applied, and the same holds
for the bivariate map below. What changes is only whether the individual
coefficients remain well behaved as the separatrix is approached.

\subsection{Bivariate relabeling}

The spin-only map holds the gap fixed against $\sigp$ on the $C$-dependent
reference geodesic. At fixed $C$ that geodesic reaches its separatrix at
$p=6+2e+Cp_C$ rather than at $6+2e$ (Sec.~\ref{sec:shifts}), so the orbit
carrying a given reference label lies at a $C$-dependent distance from its own
separatrix. Holding the gap fixed against both parameters,
\begin{align}
 g(p_{\rm FT};C,\sigp)&=g(p;0,0),\nonumber\\
 p_{\rm FT}&=p+C\Delta_C+\sigp\left(\Delta_S+C\Delta_{CS}\right),
 \label{eq:FE2def}
\end{align}
removes this dependence. Writing $g=g_0+Cg_C+\sigp g_S+C\sigp g_{CS}$ at fixed
$p$ and expanding Eq.~\eqref{eq:FE2def} to first order in each parameter,
using $C^2=\sigp^2=0$, gives
\begin{align}
 \Delta_C&=-\frac{g_C}{\partial_pg_0},\qquad
 \Delta_S=-\frac{g_S}{\partial_pg_0},\nonumber\\
 \Delta_{CS}&=-\frac{g_{CS}+\Delta_C\,\partial_pg_S+\Delta_S\,\partial_pg_C
 +\Delta_C\Delta_S\,\partial_p^2g_0}{\partial_pg_0}.
 \label{eq:FE2map}
\end{align}
Because $(p_{\rm FT}-p)^2=2C\sigp\,\Delta_C\Delta_S$ and higher powers vanish,
any observable maps as
\begin{align}
 X_C^{\rm FE2}={}&X_C^{\rm FT}+\Delta_C\,\partial_pX_0,\nonumber\\
 X_S^{\rm FE2}={}&X_S^{\rm FT}+\Delta_S\,\partial_pX_0,\nonumber\\
 X_{CS}^{\rm FE2}={}&X_{CS}^{\rm FT}+\Delta_C\,\partial_pX_S^{\rm FT}
 +\Delta_S\,\partial_pX_C^{\rm FT}\nonumber\\
 &+\Delta_{CS}\,\partial_pX_0
 +\Delta_C\Delta_S\,\partial_p^2X_0 .
 \label{eq:FE2obs}
\end{align}
We call this the bivariate gauge FE2. At $C=0$ it reduces to FE1, with
$\Delta_S=\delta p_0$, so the pure-spin coefficient $X_S^{\rm FE}$ is common to
both. FE1 is the special case $\Delta_C=0$ with the target of
Eq.~\eqref{eq:FE1gap}. Unlike FE1, FE2 also relabels the environmental
coefficient $X_C$, because the reference geodesic carrying a given label now
depends on $C$ through the separatrix shift.

\subsection{Separatrix limit and behavior away from it}
\label{sec:FEscan}

In Schwarzschild and with our signed-spin convention, the limiting shift is
the spin displacement of the separatrix~\cite{Piovano2026},
\begin{equation}
 \delta p_{\rm sep}=\lim_{\delta\to0}\delta p_0=-2\sqrt{\frac{2(1+e)}{3+e}},
 \label{eq:sepExact}
\end{equation}
which follows from the cubic form of the Schwarzschild radial potential,
Eq.~\eqref{eq:cubic} below: with $r_p$ and $r_a$ held fixed, the whole spin
shift is carried by the inner root, $\delta r_3^{\rm FT}=-E_gr_3^2/(2L_g)$.

\begin{figure*}[tb]
 \centering
 \includegraphics[width=\textwidth]{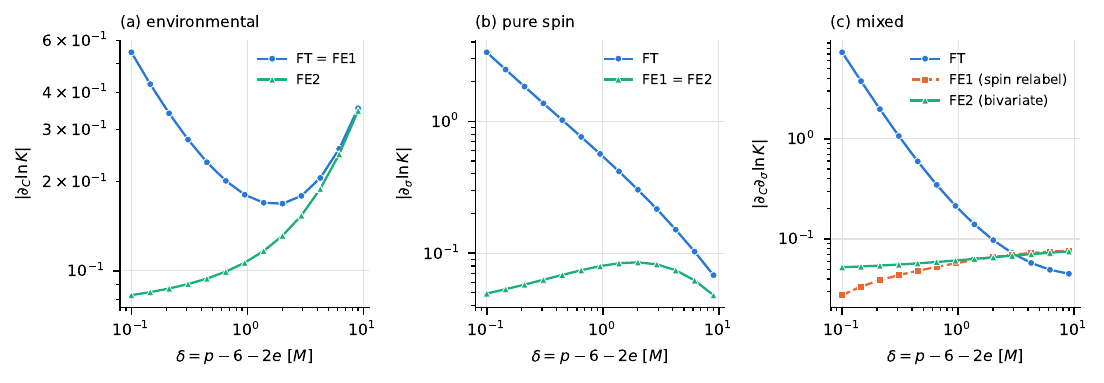}
 \caption{Absolute environmental (a), pure-spin (b), and mixed
 spin--environment (c) coefficients of $\ln K$ in the FT, spin-only FE1, and
 bivariate FE2 labelings for $e=0.4$ and $\alpha=10^3$, as functions of
 $\delta=p-6-2e$. Curves at equal reference $p$ compare labeling regularity,
 not different physical predictions. FT and FE1 share the environmental
 coefficient, and FE1 and FE2 share the pure-spin coefficient.}
 \label{fig:FE}
\end{figure*}

Figure~\ref{fig:FE} compares the three labelings over
$0.1M\le\delta\le9M$. The FT spin coefficients grow by up to two orders of
magnitude as $\delta$ decreases, while the FE1 and FE2 coefficients remain
bounded over this domain. Panel (a) shows that the FT environmental
coefficient is itself nonuniform, which the spin-only map leaves untouched.
Within this domain FE1 and FE2 differ by less than a factor of two in the
mixed coefficient; Sec.~\ref{sec:separatrix} shows that they separate
qualitatively closer to the separatrix, where only FE2 retains finite
coefficients.

\section{Separatrix structure through mixed order}
\label{sec:separatrix}

\subsection{Separatrix shifts}
\label{sec:shifts}

At fixed $e$ the eccentric separatrix is the orbit whose periapsis is a double
root of $\mathcal R$. Writing
\begin{equation}
 p_{\rm sep}=6+2e+C\,p_C+\sigp\,p_S+C\sigp\,p_{CS},
 \label{eq:psep}
\end{equation}
the three conditions
\begin{equation}
 F\equiv\left(\mathcal R(r_p),\,\mathcal R(r_a),\,\mathcal R'(r_p)\right)=0
 \label{eq:sepcond}
\end{equation}
for $z=(E^2,L^2,p)$, with $r_p=p/(1+e)$ and $r_a=p/(1-e)$, determine the
coefficients by implicit differentiation about the Schwarzschild separatrix
$z_0$:
\begin{align}
 Jz_C&=-\partial_CF,\qquad Jz_S=-\partial_\sigma F,\nonumber\\
 Jz_{CS}&=-\partial_C\partial_\sigma
 F\!\left(z_0+Cz_C+\sigp z_S;C,\sigp\right)\big|_{0},
 \label{eq:implicit}
\end{align}
where $J=\partial F/\partial z$ at $z_0$ and the last source collects
$F_{C\sigma}+F_{Cz}z_S+F_{\sigma z}z_C+F_{zz}(z_C,z_S)$.

For perturbations of the form
\begin{equation}
 A=A_0\left[1+C\,a(r)\right],\qquad B=\frac{1+C\,b(r)}{A_0},
 \label{eq:abpert}
\end{equation}
which include Eqs.~\eqref{eq:Aexp} and~\eqref{eq:Bexp} with
$a=-2\alpha/(r+\alpha)$ and $b=2\alpha(r-2)/(r+\alpha)^2$, the solution of
Eq.~\eqref{eq:implicit} is available in closed form. All perturbation data are
evaluated at the Schwarzschild separatrix turning points
$r_p=2(3+e)/(1+e)$ and $r_a=2(3+e)/(1-e)$. The spin shift is
$p_S=\delta p_{\rm sep}$ of Eq.~\eqref{eq:sepExact}. The environmental shift
involves only the lapse,
\begin{equation}
 p_C=\frac{16(3+e)}{e(1+e)}\,a'(r_p)
 -\frac{4(1+e)}{e^2}\left[a(r_a)-a(r_p)\right],
 \label{eq:pC}
\end{equation}
because geodesic turning points satisfy $E^2=A(1+L^2/r^2)$ independently of
$B$, and a constant $a$ gives zero, as covariance under a constant lapse
rescaling requires. The mixed shift is proportional to the spin shift,
\begin{align}
 \frac{p_{CS}}{p_S}={}&
 \frac{7e^3-13e^2-43e-31}{8e^2(3+e)}\left[a(r_a)-a(r_p)\right]\nonumber\\
 &-\frac{(1+e)^2(3-e)}{e^2(1-e)}\,a'(r_a)\nonumber\\
 &-\frac{3e^4+3e^3-45e^2-59e-6}{2e^2(1+e)^2}\,a'(r_p)\nonumber\\
 &+\frac{4(9-e^2)}{e(1+e)^2}\,a''(r_p)
 +\frac{(1-e)^2(3+5e)}{8e^2(3+e)}\,b(r_a)\nonumber\\
 &-\frac{(1+e)(9e^2-4e+3)}{8e^2(3+e)}\,b(r_p)
 -\frac{3-e}{2e}\,b'(r_p).
 \label{eq:pCS}
\end{align}
Three properties of Eqs.~\eqref{eq:pC} and~\eqref{eq:pCS} carry direct
physical meaning. A constant $a$ gives $p_C=p_{CS}=0$: a constant lapse is a
relabeling of the asymptotic clock and cannot move the separatrix. A constant
$b$ gives $p_{CS}=-\tfrac12b\,p_S$ exactly: it rescales the spin terms of
Eqs.~\eqref{eq:radial} and~\eqref{eq:phidot} by $(1+Cb)^{-1/2}$ while leaving
the geodesic separatrix unchanged, so it acts as a renormalization of the
spin. Finally, the poles in $e$ cancel, and
\begin{align}
 \lim_{e\to0}p_C&=-96\,a'-288\,a'',\nonumber\\
 \lim_{e\to0}p_{CS}&=\sqrt6\left(\tfrac{116}{3}a'+182\,a''+144\,a'''
 +\tfrac13b-6\,b''\right),
 \label{eq:pcirc}
\end{align}
evaluated at $r=6M$, are the environmental and mixed shifts of the innermost
stable circular orbit of the same MPD system, as they must be.

Table~\ref{tab:sep} lists the Cardoso--Hernquist values. For an extended halo
both environmental shifts carry the local-gradient factor $1/\alpha$,
\begin{align}
 \alpha\,p_C&\to-\frac{64(3+e)}{1-e^2},\nonumber\\
 \alpha\,p_{CS}&\to8\,p_S\,\frac{2e^3-15e-15}{(1-e)(1+e)^2},
 \label{eq:sepasym}
\end{align}
equal to $-259.05$ and $257.70$ at $e=0.4$, and already within $2.5\%$ of the
values at $\alpha=10^3$. At $e=0$ the first relation gives
$C\,p_C\to-192\,CM/a_0$, i.e., $r_{\rm ISCO}\simeq\mbox{$6M(1-32\,MM_H/a_0^2)$}$, in
agreement with the perturbative shift of the innermost (marginally) stable
circular geodesic of this spacetime obtained in
Refs.~\cite{Macedo2024,HaroonZhu2025}. The mixed shift has the opposite sign to both single
shifts and partially offsets them. For the fiducial $C=\sigp=10^{-4}$ and
$\alpha=10^3$ the three shifts are $-2.5\times10^{-5}M$, $-1.8\times10^{-4}M$,
and $2.5\times10^{-9}M$.

\begin{table}[tb]
\caption{Separatrix shifts of Eq.~\eqref{eq:psep} for the Cardoso--Hernquist
background at $\alpha=10^3$, from Eqs.~\eqref{eq:sepExact}, \eqref{eq:pC},
and~\eqref{eq:pCS}.}
\label{tab:sep}
\begin{ruledtabular}
\begin{tabular}{lrrr}
$e$ & $p_C$ & $p_S$ & $p_{CS}$\\
\hline
$0.1$ & $-0.1968081$ & $-1.6848471$ & $0.2000279$\\
$0.2$ & $-0.2094006$ & $-1.7320508$ & $0.2117580$\\
$0.4$ & $-0.2536744$ & $-1.8149704$ & $0.2515060$\\
$0.6$ & $-0.3504732$ & $-1.8856181$ & $0.3362902$\\
$0.8$ & $-0.6453630$ & $-1.9466571$ & $0.5901798$\\
\end{tabular}
\end{ruledtabular}
\end{table}

\subsection{Logarithmic asymptotics and the pure-spin limit}

Close to the separatrix,
$\mathcal R\simeq\tfrac12\mathcal R''(r_u)(r-r_p)(r-r_3)$ near periapsis, where
$r_u$ is the unstable circular orbit into which periapsis merges, and the
azimuthal advance per radial cycle diverges logarithmically in the gap,
\begin{align}
 K&=a_K\ln\frac1g+b_K+o(1),\nonumber\\
 a_K&=\frac{\dot\phi(r_u)}{\pi\sqrt{\mathcal R''(r_u)/2}}
 =\frac{\Omega_\phi^{u}}{\pi\lambda_t}.
 \label{eq:Kasym}
\end{align}
Here $\Omega_\phi^u$ and $\lambda_t=\sqrt{\mathcal R''(r_u)/2}\,/\,\dot t(r_u)$
are the azimuthal frequency and the coordinate-time Lyapunov
exponent~\cite{CardosoLyapunov2009} of the unstable orbit, so $a_K$ is its
whirl angle per $e$-fold of approach, divided by $\pi$. This logarithmic growth
is the whirl phase of near-separatrix zoom-whirl
orbits~\cite{GlampedakisKennefick2002,LevinPerezGiz2008}. $K$ itself therefore
has no finite separatrix limit in any labeling.
The retained perturbative coefficients of $\ln K$ remain finite
in the fixed-gap labeling constructed below.

In Schwarzschild, $a_K$ is independent of the secondary spin at linear order.
With $AB=1$, Eq.~\eqref{eq:radial} becomes cubic in $1/r$,
\begin{equation}
 r^3\mathcal R=(E^2-1)r^3+2r^2-(L^2-2\sigp EL)\,r+2L^2-6\sigp EL,
 \label{eq:cubic}
\end{equation}
and on the separatrix $r^3\mathcal R=(1-E^2)(r_a-r)(r-r_u)^2$. Matching the
$r^2$ and $r$ coefficients gives $(1-E^2)(r_a+2r_u)=2$ and
$L^2-2\sigp EL=(1-E^2)r_u(2r_a+r_u)$. With
$\mathcal R''(r_u)=2(1-E^2)(r_a-r_u)/r_u^3$ and
$\dot\phi(r_u)=(L-\sigp E)/r_u^2$,
\begin{align}
 a_K^2&=\frac{(L-\sigp E)^2}{\pi^2(1-E^2)\,r_u(r_a-r_u)}
 =\frac{2r_a+r_u}{\pi^2(r_a-r_u)}+\Ord(\sigp^2)\nonumber\\
 &=\frac{3+e}{2\pi^2e}+\Ord(\sigp^2),
 \label{eq:aK}
\end{align}
which depends on $e$ alone, because $r_u=r_p$ on the separatrix and hence
$r_a/r_u=(1+e)/(1-e)$ whatever the spin shift of $r_u$. At $e=0.4$ this gives $a_K=0.656212641$. The result is
specific to Schwarzschild, where $AB=1$ and $A=1-2M/r$ make the potential
cubic; in the Cardoso--Hernquist background the environmental and mixed
derivatives of $\ln a_K$ are nonzero.

\subsection{The labelings at the separatrix}

\begin{figure*}[tb]
 \centering
 \includegraphics[width=\textwidth]{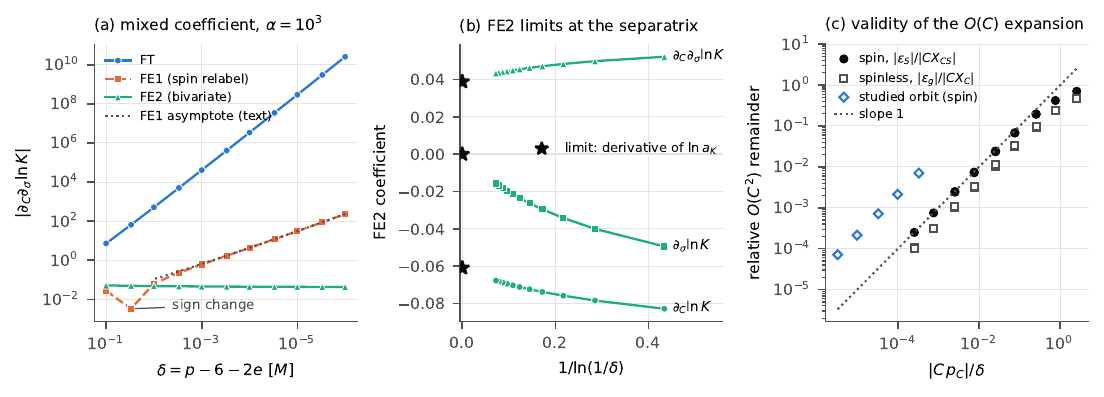}
 \caption{Behavior at the separatrix for $e=0.4$. (a) Absolute value of the
 mixed coefficient of $\ln K$ in the FT, FE1, and FE2 labelings for
 $\alpha=10^3$, with the divergent term of Eq.~\eqref{eq:FE1asym} (dotted).
 FE1 changes sign near $\delta\approx0.03M$ and then diverges, while FE2
 remains bounded. (b) FE2 coefficients against $1/\ln(1/\delta)$, approaching
 the derivatives of $\ln a_K$ (stars) of Eq.~\eqref{eq:FE2lim}; the pure-spin
 limit is zero by Eq.~\eqref{eq:aK}. (c) Relative $\Ord(C^2)$ remainders of
 Eq.~\eqref{eq:remainders} against the exact Cardoso metric, plotted against
 $|Cp_C|/\delta$ for $\delta=0.1$, $0.01$, and $0.001M$ with
 $10^{-4}\le C\le10^{-2}$ (filled circles: spin coefficient; open squares:
 spinless), together with the spin coefficient of the studied orbit of
 Sec.~\ref{sec:results} (diamonds), whose remainder is set by the ordinary
 $\Ord(C)$ scale rather than by the separatrix.}
 \label{fig:sep}
\end{figure*}

In FE2 every coefficient of $\ln K$ is a derivative at fixed $g$, so
Eq.~\eqref{eq:Kasym} gives
\begin{align}
 X_C^{\rm FE2}&\to\partial_C\ln a_K,\nonumber\\
 X_S^{\rm FE}&\to\partial_\sigma\ln a_K=0,\nonumber\\
 X_{CS}^{\rm FE2}&\to\partial_C\partial_\sigma\ln a_K,
 \label{eq:FE2lim}
\end{align}
with derivatives taken along the separatrix family at fixed $e$ and an
$\Ord(1/\ln g^{-1})$ remainder. For $\alpha=10^3$ the limits are
$\partial_C\ln a_K=-0.0609030$ and $\partial_C\partial_\sigma\ln a_K=0.0388337$;
for $\alpha=30$ they are $-0.984280$ and $0.503179$. Table~\ref{tab:gauges} and
Fig.~\ref{fig:sep} show how the coefficients approach these limits at
$\alpha=10^3$ (Appendix~\ref{app:numerics}); the approach is logarithmic, as Eq.~\eqref{eq:Kasym} implies.

\begin{table*}[tb]
\caption{Coefficients of $\ln K$ approaching the separatrix at $e=0.4$ and
$\alpha=10^3$. The last row gives the limits of Eq.~\eqref{eq:FE2lim}; FT
coefficients and the FE1 mixed coefficient have none.}
\label{tab:gauges}
\begin{ruledtabular}
\begin{tabular}{lrrrrrr}
$\delta/M$ & $X_S^{\rm FT}$ & $X_S^{\rm FE}$ & $X_{CS}^{\rm FT}$
 & $X_{CS}^{\rm FE1}$ & $X_{CS}^{\rm FE2}$ & $X_C^{\rm FE2}$\\
\hline
$10^{-1}$ & $-3.34187$ & $-0.0494208$ & $7.27748$ & $0.0275245$ & $0.0522005$ & $-0.0828025$\\
$10^{-2}$ & $-23.2276$ & $-0.0341795$ & $5.14982\times10^{2}$ & $-0.0657042$ & $0.0483550$ & $-0.0758142$\\
$10^{-3}$ & $-178.923$ & $-0.0263138$ & $4.09140\times10^{4}$ & $-0.615496$ & $0.0462681$ & $-0.0723740$\\
$10^{-4}$ & $-1457.59$ & $-0.0214352$ & $3.40051\times10^{6}$ & $-4.32600$ & $0.0449373$ & $-0.0702471$\\
$10^{-5}$ & $-1.23004\times10^{4}$ & $-0.0180888$ & $2.90882\times10^{8}$ & $-31.0587$ & $0.0440110$ & $-0.0687884$\\
$10^{-6}$ & $-1.06399\times10^{5}$ & $-0.0156470$ & $2.54085\times10^{10}$ & $-232.651$ & $0.0433288$ & $-0.0677239$\\
\hline
limit & -- & $0$ & -- & -- & $0.0388337$ & $-0.0609030$\\
\end{tabular}
\end{ruledtabular}
\end{table*}

The pure-spin coefficient approaches its vanishing limit only logarithmically.
Writing $\beta_K=b_K/a_K$, Eq.~\eqref{eq:Kasym} gives
$X_S^{\rm FE}\simeq c_S/(\ln g^{-1}+\beta_K)$ with $c_S=\partial_\sigma\beta_K$;
at $e=0.4$, $\beta_K=3.79342$ and $c_S=-0.266908$. This slow approach is what
defeats the spin-only map. FE1 and FE2 differ only by the environmental
relabeling $\Delta_C$ of FE2. For fixed $(C,\sigp)$ the gap is monotonic in
the FT label, so the FE1 orbit with label $p$ coincides with the FE2 orbit
with label $p-C\Delta_C$, and composing the two maps gives the exact relation
\begin{equation}
 X_{CS}^{\rm FE1}=X_{CS}^{\rm FE2}-\Delta_C\,\partial_pX_S^{\rm FE}.
 \label{eq:FE1FE2}
\end{equation}
As $g\to0$, $\Delta_C\to p_C$ and $g\simeq(3+e)\delta/(1+e)^2$, so
\begin{equation}
 X_{CS}^{\rm FE1}\simeq X_{CS}^{\rm FE2}
 -\frac{p_C\,c_S}{\delta\left(\ln g^{-1}+\beta_K\right)^2}.
 \label{eq:FE1asym}
\end{equation}
The mixed FE1 coefficient therefore diverges as $p_C/[\delta\ln^2(1/\delta)]$.
The mechanism is geometric: the environment moves the separatrix, a
relabeling in the spin alone cannot absorb that displacement, and the residual
label shift acts on a spin coefficient that is still converging
logarithmically. Because $\partial_pX_S^{\rm FE}$ does not depend on $\alpha$,
the ratio of the FE1 mixed coefficients at $\alpha=30$ and $\alpha=10^3$
tends to $p_C(30)/p_C(10^3)=18.30$. For $\alpha=10^3$ the divergent term of
Eq.~\eqref{eq:FE1asym} becomes comparable to the FE2 value near
$\delta\approx0.03M$, which is where FE1 changes sign
[Fig.~\ref{fig:sep}(a)]. Its amplitude at $\delta\ge0.1M$ is small, which is
why FE1 appears bounded over the domain of Fig.~\ref{fig:FE}. Among the labelings considered here, only FE2 keeps all retained
perturbative coefficients of $\ln K$ bounded up to the separatrix.

\subsection{Domain of validity of the environmental expansion}
\label{sec:validity}

The first-order expansion in $C$ is itself nonuniform near the separatrix,
for the same geometric reason. In FT labels the distance of an orbit from its
own separatrix is $\delta-Cp_C-\sigp p_S$, so the expansion requires
$\delta\gg|Cp_C|+|\sigp p_S|$, that is, $\delta\gg2\times10^{-4}M$ for the
fiducial $C=\sigp=10^{-4}$. To quantify this we compare with the exact metric
of Eqs.~\eqref{eq:AB}--\eqref{eq:upsilon} at finite $C$, keeping the same
linear-spin MPD system (Appendix~\ref{app:numerics}). For $X=\ln K$ in FT labels we define the remainders
\begin{align}
 \varepsilon_g&=X_g(C)-X_0-CX_C,\nonumber\\
 \varepsilon_S&=X_S(C)-X_S(0)-CX_{CS},
 \label{eq:remainders}
\end{align}
where $X_g(C)$ is the spinless value and $X_S(C)$ the coefficient of $\sigp$,
both in the exact metric. Treating the two sectors separately keeps an
$\Ord(C^2)$ error in the spinless sector from masking the mixed term.

At the fiducial orbit both remainders are $\Ord(C^2)$, and the relative
remainders $|\varepsilon_g|/|CX_C|$ and $|\varepsilon_S|/|CX_{CS}|$ are
$0.55\,C$ and $0.71\,C$, below $1\%$ even at $C=10^{-2}$, i.e., $M_H=10M$.
Approaching the separatrix at $e=0.4$ and $\alpha=10^3$, the relative
remainders grow approximately as $|Cp_C|/\delta$ [Fig.~\ref{fig:sep}(c)].
While $|Cp_C|/\delta<0.1$, the spin-coefficient ratio stays within about
$12\%$ of this estimate and the spinless ratio is $0.40$--$0.44$ of it; beyond
$|Cp_C|/\delta\approx0.25$ both fall increasingly below it. This is an
empirical scaling for the two $\ln K$ remainders at one pair $(e,\alpha)$. It
is not a general error bound for every observable, and it does not probe the
$\Ord(\sigp^2)$ terms, which the linear-spin MPD system does not contain. For
the orbits of Fig.~\ref{fig:FE}, with $\delta\ge0.1M$ and $C=10^{-4}$, the
estimate is at most $2.5\times10^{-4}$.

\section{Closed circular limit}
\label{sec:circular}

The circular limit admits closed-form expressions, which make the
environmental and spin structure of the frequencies explicit. For $x=r/M>6$,
\begin{align}
 M\Omp&=x^{-3/2}\left[1+C F_\phi(x,\alpha)\right],\label{eq:circphi}\\
 M^2\Omr^2&=\frac{x-6}{x^4}+C G_r(x,\alpha),\label{eq:circr}
\end{align}
where
\begin{align}
 F_\phi={}&\frac{\alpha(x^2-4x-2\alpha)}{2(x+\alpha)^2},\label{eq:Fphi}\\
 G_r={}&\frac{\alpha}{x^4(x+\alpha)^3}
 \big[-2\alpha^2x+12\alpha^2+3\alpha x^3-22\alpha x^2\nonumber\\
 &+60\alpha x-24\alpha+x^4-12x^3+40x^2-24x\big].
 \label{eq:Gr}
\end{align}
The pure-spin pieces are
\begin{equation}
 M\Omp\big|_S=-\frac{3\sigp}{2x^3},\qquad
 M^2\Omr^2\big|_S=\frac{3\sigp(x+2)}{x^{11/2}},
 \label{eq:spinchecks}
\end{equation}
in agreement with standard circular MPD results~\cite{Jefremov2015};
equatorial aligned-spin circular orbits and epicyclic frequencies in
Schwarzschild have also been examined recently within the same pole--dipole
framework~\cite{Uktamov2026}.

Expanding the frequency ratio as
\begin{equation}
 \ln K=\ln K_0+C\mathcal F_C+\sigp\mathcal F_S
 +C\sigp\mathcal F_{CS},
 \label{eq:lnKexp}
\end{equation}
the first two coefficients are
\begin{align}
 \mathcal F_C&=-\frac{\alpha(x-2)
 [\alpha x^2-3\alpha x+6\alpha-x^2+6x]}
 {(x+\alpha)^3(x-6)},\label{eq:FC}\\
 \mathcal F_S&=-\frac{3(x-2)}{x^{3/2}(x-6)}.\label{eq:FS}
\end{align}
Solving the circular MPD conditions and expanding the epicyclic frequency
gives the mixed spin--environment correction to the periastron advance,
\begin{equation}
 \mathcal F_{CS}=\frac{\alpha(x-2)\mathcal P(x,\alpha)}
 {2x^{3/2}(x+\alpha)^4(x-6)^2},
 \label{eq:FCS}
\end{equation}
with
\begin{align}
 \mathcal P={}&13\alpha^2x^3-66\alpha^2x^2+108\alpha^2x+72\alpha^2
 \nonumber\\
 &+22\alpha x^4-118\alpha x^3+36\alpha x^2+432\alpha x
 \nonumber\\
 &-3x^5+62x^4-360x^3+576x^2.
 \label{eq:poly}
\end{align}
The generic eccentric coefficients reduce to
Eqs.~\eqref{eq:FC}--\eqref{eq:FCS} as $e\to0$, with corrections of order
$e^2$. The factor $(x-6)^{-2}$ in $\mathcal F_{CS}$, one power stronger than
in $\mathcal F_C$ and $\mathcal F_S$, arises because the environment and the
spin both displace the innermost stable circular orbit: the coefficient of
$(x-6)^{-2}$ is exactly $\tfrac12p_Cp_S$ evaluated at $e=0$, half the product
of the two single displacements of Sec.~\ref{sec:shifts}. For a Schwarzschild
black hole surrounded by a quintessence field, the linear-in-spin periastron
precession of nearly circular orbits was obtained in Ref.~\cite{Giri2023};
Eqs.~\eqref{eq:FS} and~\eqref{eq:FCS} give the spin and mixed
spin--environment coefficients for the Cardoso--Hernquist halo.

In the extended-halo regime $\alpha\gg x$, the coefficients reduce to
\begin{align}
 \mathcal F_C={}&-\frac{x^3-5x^2+12x-12}{(x-6)\alpha}
 +\Ord(\alpha^{-2}),\label{eq:FCasym}\\
 \mathcal F_{CS}={}&\frac{(x-2)(13x^3-66x^2+108x+72)}
 {2x^{3/2}(x-6)^2\alpha}+\Ord(\alpha^{-2}).
 \label{eq:FCSasym}
\end{align}
Both coefficients of the \emph{ratio} carry an explicit factor $1/\alpha$,
whereas $F_\phi\to-1$ in the same limit, so the leading $\Ord(C)$ change in
each individual coordinate frequency is a common redshift. The ratio therefore
first responds at the local-gradient scale $C/\alpha$, exactly as anticipated
from Eq.~\eqref{eq:nearzone}, and the same suppression carries over to the
mixed coefficient.

\section{Results for a fiducial configuration}
\label{sec:results}

\subsection{Benchmark orbit}

We choose a strong-field benchmark
\begin{align}
 M&=10^6M_\odot,\quad \mu=100M_\odot,\quad q=10^{-4},\nonumber\\
 p&=14.5M,\quad e=0.4,
 \label{eq:fid1}
\end{align}
with $\chi=\cos\beta=1$, $C=10^{-4}$, and $\alpha=10^3$. This corresponds to
$M_H=0.1M$ and $a_0=10^3M$; it is a compact Hernquist-like benchmark, not a
canonical galactic halo. The physical spin for this benchmark is
$\sigp=q\chi\cos\beta=10^{-4}$; formal values $\sigp\sim0.1$--$1$, sometimes
used in the spinning-particle literature, lie outside the EMRI scaling assumed
here and are not considered.

Table~\ref{tab:fid} separates the environmental, spin, and mixed pieces of
each observable. The dimensionless mixed contribution to the orbital ratio $K$
is $9.32\times10^{-10}$, a well-defined conservative $Cq$ cross-term. The
background-geodesic precession ratio has environmental shift
$CP_g^{(C)}=-3.85\times10^{-5}$; its $\sigp$ and $C\sigp$ entries are left
unassigned because, by the argument of Sec.~\ref{sec:precession}, they lie
beyond the transport information available at linear spin. They are not small
quantities that we have chosen to neglect.

\begin{figure}[tb]
 \centering
 \includegraphics[width=\columnwidth]{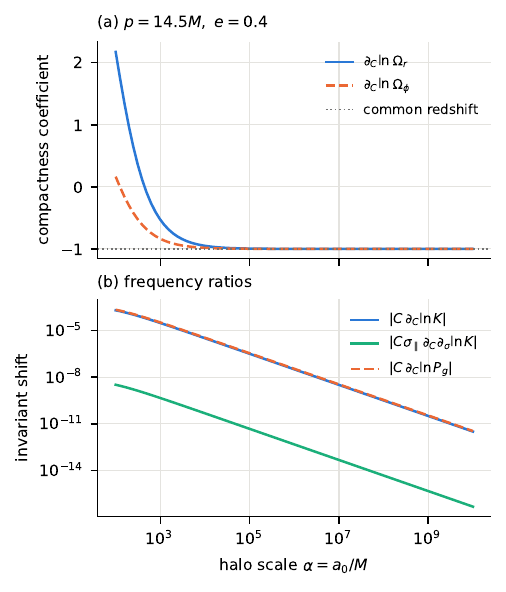}
 \caption{Environmental scaling at $p=14.5M$, $e=0.4$, $C=10^{-4}$, and
 $\sigp=10^{-4}$. (a) The individual orbital-frequency coefficients approach
 the common constant-lapse redshift. (b) The magnitudes of the environmental
 shifts of $\ln K$ and of the background-geodesic precession ratio $\ln\Pg$,
 together with the mixed $C\sigp$ shift of $\ln K$, fall with the
 local-gradient scale.}
 \label{fig:scaling}
\end{figure}

\begin{table*}[tb]
\caption{Dimensionless observables and additive shifts for the benchmark of
Eq.~\eqref{eq:fid1}. Dashes in the background-geodesic precession rows denote
coefficients that are not assigned at linear spin, rather than zeros.}
\label{tab:fid}
\begin{ruledtabular}
\begin{tabular}{lrrrr}
$X$ & $X_0$ & $CX_C$ & $\sigp X_S$ & $C\sigp X_{CS}$\\
\hline
$M\Omr$ & $1.11296\times10^{-2}$ & $-5.91\times10^{-7}$ & $4.96\times10^{-8}$ & $-7.02\times10^{-12}$\\
$M\Omp$ & $1.45605\times10^{-2}$ & $-1.22\times10^{-6}$ & $-5.31\times10^{-8}$ & $5.45\times10^{-12}$\\
$M\Ompsig$ & $1.29402\times10^{-2}$ & $-1.12\times10^{-6}$ & -- & --\\
$K$ & $1.30827$ & $-4.02\times10^{-5}$ & $-1.06\times10^{-5}$ & $9.32\times10^{-10}$\\
$\Pg$ & $1.16269$ & $-3.85\times10^{-5}$ & -- & --\\
$U$ & $1.10345$ & $1.10\times10^{-4}$ & $-2.57\times10^{-7}$ & $-2.77\times10^{-11}$\\
\end{tabular}
\end{ruledtabular}
\end{table*}

The table also makes the clock/gradient split visible directly. The averaged
redshift $U$ receives an environmental shift of order $10^{-4}\sim C$, whereas
the ratios $K$ and $\Pg$ receive shifts of order $4\times10^{-5}$, suppressed
relative to $C$ by roughly the expected factor. The individual coordinate
frequencies inherit the large common piece; only the ratios isolate the local
geometry. The negative environmental shift of $K$ is the reduction of the
apsidal precession found for eccentric geodesics in Hernquist-type
halos~\cite{Dai2024,Destounis2023}.

\subsection{Scaling with the halo scale length}

Figure~\ref{fig:scaling} separates the mass--redshift degeneracy from local
information by varying $\alpha$ at fixed $C$. Both individual orbital
frequencies approach the common coefficient $-1$, so the environment acts
asymptotically as a pure lapse rescaling. In contrast, the environmental
pieces of $K$ and $\Pg$ decay as $1/\alpha$, and the mixed coefficient of $K$
does so as well. No mixed precession curve is plotted, for the order-counting
reason given above. The large coordinate-frequency redshift is therefore
cleanly separated from the much smaller independent environmental information
carried by the ratios.

\subsection{Harmonic locations and a phase diagnostic}

Representative frequencies are given in Table~\ref{tab:harmonics}. The
adjacent precession-sideband separation at linear spin is
$\Ompsig/(2\pi M)=4.18130\times10^{-4}\,\mathrm{Hz}$, with environmental shift
$\delta f_C=-3.60\times10^{-8}\,\mathrm{Hz}$. We do not assign $\sigp$ or
$C\sigp$ shifts to this splitting at the present order.

\begin{table*}[tb]
\caption{Harmonic locations and additive shifts in Hz for the benchmark of
Eq.~\eqref{eq:fid1}. For the $k=1$ linear-$S_\perp$ sideband, dashes denote
spin-dependent frequency shifts that are beyond the order assigned to the
transport phase.}
\label{tab:harmonics}
\begin{ruledtabular}
\begin{tabular}{lrrrr}
$(m,n,k)$ & $f_0$ & $\delta f_C$ & $\delta f_S$ & $\delta f_{CS}$\\
\hline
$(2,0,0)$ & $9.410\times10^{-4}$ & $-7.88\times10^{-8}$ & $-3.43\times10^{-9}$ & $3.52\times10^{-13}$\\
$(2,-1,0)$& $5.813\times10^{-4}$ & $-5.97\times10^{-8}$ & $-5.03\times10^{-9}$ & $5.79\times10^{-13}$\\
$(2,1,0)$ & $1.301\times10^{-3}$ & $-9.79\times10^{-8}$ & $-1.82\times10^{-9}$ & $1.26\times10^{-13}$\\
$(2,0,1)$ & $1.359\times10^{-3}$ & $-1.15\times10^{-7}$ & -- & --\\
\end{tabular}
\end{ruledtabular}
\end{table*}

Holding the orbit fixed for one year gives, for the $(m,n)=(2,0)$ line,
\begin{equation}
 (\delta\Phi_C,\delta\Phi_S,\delta\Phi_{CS})
 =(-15.63,\ -0.680,\ 6.99\times10^{-5})\ \mathrm{rad}.
 \label{eq:dephasing}
\end{equation}
This is a scale diagnostic only. A genuine waveform dephasing requires
simultaneous evolution of the orbital elements, spin-dependent dissipative
fluxes, environmental dissipation, and the remaining first post-adiabatic
terms~\cite{Wardell2023,Rahman2026}; a frozen-orbit estimate neither includes
the secular back-reaction of these terms on each other nor respects the fact
that the orbit itself shrinks over the year. The numbers in
Eq.~\eqref{eq:dephasing} indicate the relative sizes of the three sectors, not
their measurability.

\subsection{Frequency on the 3:2 rational-frequency surface}

A label-independent comparison evaluates the shifts on a surface of constant
frequency ratio rather than at fixed coordinate radius. Let
$K(p_\star,e;C,\sigp)=3/2$. Expanding
$p_\star=p_0+Cp^\star_C+\sigp p^\star_S+C\sigp p^\star_{CS}$, where the stars
distinguish these coefficients from the separatrix shifts of
Eq.~\eqref{eq:psep}, and differentiating implicitly gives the displacement
coefficients. Because $p_\star$ is itself a label, we also evaluate the
invariant frequency $\ln\Omp$ on the surface. For the fiducial $e$ and
$\alpha$,
\begin{align}
 p_0&=10.88899904M,\quad p_\star=10.88838502M,\label{eq:resP}\\
 \ln(M\Omp)_0&=-3.777105248,\nonumber\\
 \ln(M\Omp)_\star&=-3.777111866.
 \label{eq:resOm}
\end{align}
The additive pieces in the second pair are $-3.9968\times10^{-5}$,
$3.3353\times10^{-5}$, and $-3.289\times10^{-9}$ for $C$, $\sigp$, and
$C\sigp$, respectively. The environment alone moves the surface inward,
$Cp^\star_C=-3.46\times10^{-4}M$, the same direction in which geodesics with a
fixed rational frequency ratio move as the halo compactness
grows~\cite{Destounis2023}. The environmental and spin terms in $\ln\Omp$
partially cancel on this surface, which is why a coordinate-radius shift alone would be a
misleading diagnostic. This surface is a label-independent benchmark rather
than a resonance condition. The transient-resonance jumps analyzed in
Ref.~\cite{FlanaganHinderer2012} require commensurability of the \emph{radial
and polar} frequencies; in an axisymmetric background the azimuthal frequency
does not enter that condition, and the spherically symmetric equatorial motion
considered here has no independent polar frequency at all. A $3{:}2$ ratio of
$\Omp$ to $\Omr$ is here a closed-orbit
condition~\cite{LevinPerezGiz2008}: since $K-1=1/2$, it is the periodic orbit
with zoom number 2, whirl number 0, and vertex number 1 in its zoom--whirl
taxonomy. Periodic orbits of
this family and their gravitational waveforms have been computed for spinless
particles in the same spacetime~\cite{HaroonZhu2025}; the shifts above give
the spin and mixed spin--environment corrections to the location and
frequency of such an orbit.

\section{Relation to recent environmental studies}
\label{sec:comparison}

Recent environmental EMRI studies address two complementary directions beyond
the conservative sector considered here. Relativistic calculations treat
matter-coupled gravitational-wave fluxes in spherical backgrounds, scalar
fluxes and dynamical friction for ultralight dark matter, and fully
relativistic collisionless environments, showing that both the matter model
and the force prescription affect the
waveform~\cite{CardosoPRL2022,Speeney2024,Gliorio2025,DuqueULDM2024,Vicente2025}. At the
waveform level, post-adiabatic and two-parameter frameworks organize
dark-matter corrections and make the mixed mass-ratio--environment ordering
explicit, while parameter studies demonstrate correlations between
astrophysical and non-GR
corrections~\cite{Rahman2026,PolcarWitzany2025,ZiRahmanKumar2026}. The present
calculation instead isolates the generic-eccentric conservative
secondary-spin sector, with particular emphasis on the mixed $C\sigp$
frequency coefficient and on the separatrix.

The scale lengths used here, from $\alpha=30$ in the separatrix analysis to
the fiducial $\alpha=10^3$, are controlled strong-gradient tests rather than
models of particular galactic nuclei; the larger values in
Fig.~\ref{fig:scaling} only display the asymptotic scaling. Relativistic
rotating-spike models~\cite{Mitra2025} and collapse-formed dark-matter
mounds~\cite{Caiozzo2026} show that translating these benchmarks into
astrophysical models requires the formation history, phase-space structure,
and central spin.

Gas disks affect the orbit through a different mechanism. Relativistic
eccentric-disk calculations find migration, drag, and eccentricity evolution
that depend on disk properties~\cite{DuqueAccretion2025,Hegade2025}, and the
disk-crossing analysis of Zeng and Pan shows how impulsive interactions can
align and circularize captured objects~\cite{ZengPan2026}. In a combined
model, the conservative frequencies derived here would supply the
instantaneous spectral basis for a forced-MPD osculating-element scheme, with
the environmental and spin sectors entering as separate perturbing forces.
Disk-driven inclination evolution would also change $\cos\beta$ and hence
$\sigp$, so the spin--environment contribution can evolve even when the spin
magnitude is fixed. Neither effect is captured by a spherical metric
deformation alone.

\section{Summary and outlook}
\label{sec:conclusions}

A Cardoso--Hernquist halo modifies the spin--curvature interaction of an
eccentric secondary through a mixed $C\sigp$ sector: the mixed separatrix
shift is proportional to the vacuum spin shift, and the environmental shift of
the separatrix breaks the fixed-eccentricity regularization that keeps spin
corrections finite in vacuum. We obtained these results from the conservative
linear-in-spin MPD dynamics, expanded to first order in $C$, with regular
quadratures for the spin-corrected radial and azimuthal frequencies, the
periastron advance, the averaged redshift, orbital harmonic locations, and
rational-frequency surfaces.

The environment and the spin both move the eccentric separatrix. We give the
environmental and mixed shifts $p_C$ and $p_{CS}$ in closed form for arbitrary
static spherical perturbations of $A$ and $B$. The environmental shift $p_C$
depends on the lapse alone, the mixed shift $p_{CS}$ is proportional to the
vacuum spin shift, and in the circular limit both reduce to the corresponding
shifts of the innermost stable circular orbit.

Because the environment moves the separatrix, the spin-only relabeling FE1
cannot hold fixed an orbit's distance from its own separatrix, and its mixed
coefficient of $\ln K$ diverges as $p_C/[\delta\ln^2(1/\delta)]$. The
bivariate relabeling FE2 also absorbs $p_C$ and keeps every coefficient of
$\ln K$ bounded. At the separatrix these coefficients tend to derivatives of
$\ln a_K$, where $\pi a_K=\Omega_\phi^u/\lambda_t$ is the whirl angle per
$e$-fold of approach to the unstable circular orbit. In Schwarzschild the
pure-spin limit vanishes exactly at linear spin. These bounded quantities are
coefficients of $\ln K$; $K$ itself diverges logarithmically in every
labeling.

The environmental corrections separate into a common redshift and a
local-gradient effect. In the near zone of an extended Hernquist-like
distribution, the leading change in $g_{tt}$ acts as a constant external
potential. Individual coordinate-time frequencies therefore acquire an
$\Ord(C)$ redshift relative to the asymptotic clock, which mimics a heavier
black hole, even though the local orbital geometry changes far less. The
ratios $K=\Omp/\Omr$ and $\Pg=\Ompsig/\Omrg$ remove this common redshift and
first respond at the local-gradient scale $C/\alpha=MM_H/a_0^2$. The orbital
ratio also retains the $\sigp$ and $C\sigp$ MPD terms, whereas $\Pg$ is an
environmental transport diagnostic at the order considered here. Both the
large-$\alpha$ circular formulas and the eccentric results display this
scaling, and the separatrix shifts carry the same $1/\alpha$ suppression.

For a compact secondary, $\sigp=q\chi\cos\beta$, so the mixed correction to
the invariant ratio $K$ scales schematically as $Cq/\alpha$. The
$\sim10^{-9}$ mixed shift in $K$ at the fiducial orbit, with $q=10^{-4}$, is
consistent with this EMRI and extended-halo hierarchy. The mixed term
nevertheless remains conceptually distinct from the pure-spin and
pure-environment shifts: it measures the environmental modification of the
spin--curvature force and cannot be reconstructed from separate vacuum-spin
and spinless-environment calculations.

The geodesic spin-precession rate in a general static spherical metric
contains a factor $1/\sqrt{AB}$, which covariance under a constant lapse
rescaling requires and direct parallel transport in the exact metric
confirms. The expression of Ref.~\cite{WitzanyPiovano2024} is exact for the
Schwarzschild case developed there but needs this factor once $AB\neq1$
(Appendix~\ref{app:tetrad}). Like the separatrix shifts, this result holds for
any static spherical metric, not only the Cardoso--Hernquist profile.

The calculation assumes a static, spherically symmetric background and a
pole--dipole secondary, retains only terms linear in the secondary spin, and
expands the environmental geometry to first order in $C$. It therefore omits
the spin of the central black hole and the generic three-frequency motion of
Kerr orbits; Piovano's analytic treatment of eccentric spinning-particle
motion in Kerr spacetime~\cite{Piovano2026} provides a route to rotating
backgrounds. With the EMRI scaling used here, the spin-induced quadrupole
enters at higher order in the mass ratio. The perturbative results are not
intended for configurations with $C\sim1$. Because the spin is parallel
transported on the $C$-dependent reference geodesic at this order, we assign
no independent $\Ord(\sigp)$ or $\Ord(C\sigp)$ corrections to the transport
phase; inserting spin-shifted constants into the geodesic formula would give
only a partial correction. We also do not compute sideband amplitudes, which
require a waveform source with $S_\perp\neq0$.

Like the spin expansion at fixed turning points, the first-order environmental
expansion is not uniform near the separatrix. In comparisons with the exact
metric at $e=0.4$ and $\alpha=10^3$ (Sec.~\ref{sec:validity}), the relative
$\Ord(C^2)$ remainders of $\ln K$ grow approximately as $|Cp_C|/\delta$, both
for the spinless value and for the linear-spin coefficient. This growth is an
empirical scaling rather than a general error bound; for the orbits of
Fig.~\ref{fig:FE} ($\delta\ge0.1M$, $C=10^{-4}$) the estimate is at most
$2.5\times10^{-4}$. Far from the separatrix the relative remainder is set by
the ordinary $\Ord(C)$ scale and stays below $1\%$ at the fiducial orbit even
for $C=10^{-2}$.

No radiation reaction or direct matter force enters the orbital evolution, so
the frozen-orbit phase accumulations of Eq.~\eqref{eq:dephasing} are scale
diagnostics rather than inspiral dephasings. The small conservative
local-gradient effect should also not be extrapolated to the dissipative
environmental mechanisms surveyed in Sec.~\ref{sec:comparison}, which this
calculation omits, or to matter distributions with substantially different
inner profiles. A self-consistent waveform calculation would evolve the
orbital elements with gravitational-wave fluxes, spin-dependent dissipative
effects, and the relevant relativistic environmental forces, and would
incorporate spinning-body flux balance within first post-adiabatic dynamics
and two-parameter environmental perturbation
theory~\cite{Grant2025,MathewsPound2025,MathewsEtAl2026,PolcarWitzany2025}.

The split into a common redshift and local-gradient effects relies on an
asymptotically normalized time coordinate, and we have not established its
extension to rotating or nonstationary environments. Within the static,
spherically symmetric setting considered here, we recommend separating
environmental frequency shifts into a common redshift relative to the
asymptotic clock and dimensionless local-gradient observables before
interpreting the latter as independent strong-field information.

\begin{acknowledgments}
The author acknowledges the Department of Science and Technology (DST),
Government of India, for financial assistance under the DST--ANRF SURE (SERB)
research grant (File No: ANRF/SUR/2022/001497).
Claude (Opus 5.5) was used in the late stages of the project to refine the codes and to assist in the drafting of the final manuscript. All AI products were independently verified by the author, who takes full responsibility for the accuracy and content of this paper.
\end{acknowledgments}

\section*{Data availability}
The notebooks and the codes used to generate the results supporting this article are available from the author upon reasonable request.

\appendix

\section{Covariant precession tetrad}
\label{app:tetrad}

Along the $C$-dependent reference geodesic
\begin{equation}
 u_g^\mu=\left(\frac{E_g}{A},\dot r_g,\frac{L_g}{r^2},0\right),
 \qquad
 Q_g\equiv L_g^2+r^2 ,
\end{equation}
the polar vector $r^{-1}\partial_\theta$ is parallel transported, so only the
two remaining directions orthogonal to $u_g^\mu$ rotate. We span them by
\begin{align}
 \widetilde e_{(1)}^\mu&=\left(
 \frac{\dot r_g\,r\sqrt B}{\sqrt{AQ_g}},
 \frac{E_gr}{\sqrt{ABQ_g}},0,0\right),
 \label{eq:e1}\\
 \widetilde e_{(2)}^\mu&=\left(
 \frac{E_gL_g}{A\sqrt {Q_g}},
 \frac{L_g\dot r_g}{\sqrt {Q_g}},
 \frac{\sqrt {Q_g}}{r^2},0\right),
 \label{eq:e2}
\end{align}
the second being the normalized projection of the azimuthal direction.
Because $u_g^\mu$ is geodesic and the motion is symmetric under reflection
through the equatorial plane, the pair rotates only into itself,
\begin{align}
 \frac{D\widetilde e_{(1)}^\mu}{\dd\tau}&=\omega\,\widetilde e_{(2)}^\mu,
 \qquad
 \frac{D\widetilde e_{(2)}^\mu}{\dd\tau}=-\omega\,\widetilde e_{(1)}^\mu,
 \nonumber\\
 \omega&=\frac{E_gL_g}{\sqrt{AB}\,Q_g},
 \label{eq:rotation1form}
\end{align}
where $\omega=g_{\mu\nu}\widetilde e_{(2)}^\mu D\widetilde e_{(1)}^\nu/\dd\tau$
follows from the Levi-Civita connection. The rotated pair
$e_{(1)}=\cos\psi_g\,\widetilde e_{(1)}-\sin\psi_g\,\widetilde e_{(2)}$,
$e_{(2)}=\sin\psi_g\,\widetilde e_{(1)}+\cos\psi_g\,\widetilde e_{(2)}$
obeys $De_{(a)}/\dd\tau=(\omega-\dot\psi_g)\,\epsilon_{ab}\,e_{(b)}$, with
$\epsilon_{12}=-\epsilon_{21}=1$, and is parallel transported if and only if
$\dot\psi_g=\omega$, which is Eq.~\eqref{eq:psidot}.

In the notation of Ref.~\cite{WitzanyPiovano2024} ($A\to f$, $B\to h$,
$L_g\to\mathcal J$), Eq.~\eqref{eq:e1} coincides with their Eq.~(22), but
their Eq.~(23) has $\mathcal J\dot r/r$ in the radial slot of
$\widetilde e_{(2)}$. The resulting vector $\widetilde e_{(2)}^{\,\prime}$ is
neither unit nor orthogonal to $u_g^\mu$ away from the turning points,
\begin{align}
 \widetilde e_{(2)}^{\,\prime}\cdot\widetilde e_{(2)}^{\,\prime}-1
 &=\frac{L_g^4B\dot r_g^{\,2}}{r^2Q_g},\nonumber\\
 u_g\cdot\widetilde e_{(2)}^{\,\prime}
 &=\frac{L_gB\dot r_g^{\,2}\left(\sqrt{Q_g}-r\right)}{r\sqrt{Q_g}} ,
 \label{eq:denomdefect}
\end{align}
and does not reproduce their Eq.~(24), so the difference appears to be
typographical. Their rate $\dot\psi=\mathcal E\mathcal J/(\mathcal J^2+r^2)$
agrees with Eq.~\eqref{eq:psidot} when $AB=1$, as in their Schwarzschild
application and in Ref.~\cite{Pang2025}; for $AB\neq1$ the factor
$1/\sqrt{AB}$ is required by covariance under a constant rescaling of the
lapse (Sec.~\ref{sec:precession}). Direct integration of
$De^\mu/\dd\tau=0$ along the fiducial geodesic in the exact Cardoso metric
reproduces the integral of Eq.~\eqref{eq:psidot}, and fails to do so
without this factor.

\section{Turning-point spin solve}
\label{app:roots}

With $u=E^2$ and $v=L^2$ expanded as in Sec.~\ref{sec:quadratures}, the root
conditions $\mathcal R(r_p)=\mathcal R(r_a)=0$ of Eq.~\eqref{eq:radial} at
first order in $\sigp$ give
\begin{equation}
 \begin{pmatrix}a_p&b_p\\a_a&b_a\end{pmatrix}
 \begin{pmatrix}u_s\\v_s\end{pmatrix}
 =-\begin{pmatrix}c_p\\c_a\end{pmatrix},
 \label{eq:rootmatrix}
\end{equation}
where, at $r_i\in\{r_p,r_a\}$ with $A_i=A(r_i)$ and $B_i=B(r_i)$,
\begin{equation}
 a_i=\frac{1}{A_iB_i},\quad
 b_i=-\frac{1}{B_i r_i^2},\quad
 c_i=\frac{E_gL_g(2A_i-r_iA_i')}{(A_iB_i)^{3/2}r_i^2}.
\end{equation}
The solution is
\begin{align}
 u_s&=\frac{b_pc_a-b_ac_p}{D},\qquad
 v_s=\frac{a_ac_p-a_pc_a}{D},\nonumber\\
 D&=a_pb_a-a_ab_p
 =\frac{A_pr_a^2-A_ar_p^2}{A_pA_aB_pB_a\,r_p^2r_a^2}.
\end{align}
The numerator of $D$ is the denominator of Eqs.~\eqref{eq:Eg}
and~\eqref{eq:Lg}, so the solve is regular wherever the reference geodesic
exists and degenerates only in the circular limit (Sec.~\ref{sec:circular}).
In Schwarzschild,
\begin{align}
 a_i&=1,\qquad b_i=-\frac{A_i}{r_i^2},\qquad
 c_i=\frac{2E_gL_g(r_i-3M)}{r_i^3},\nonumber\\
 D&=\frac{A_p}{r_p^2}-\frac{A_a}{r_a^2},
\end{align}
and $D>0$ because $A/r^2=(r-2M)/r^3$ decreases for $r>3M$, while $r_p\ge4M$
for every orbit on or outside the separatrix. Expanding every entry to first
order in $C$ yields the $C\sigp$ parts of $E^2$ and $L^2$. Since $D$ stays
finite at the separatrix, the nonuniformity addressed in Sec.~\ref{sec:FE}
arises not here but from the merger of the inner root with periapsis.

\section{Computational method}
\label{app:numerics}

All coefficients follow from exact first-order arithmetic, without finite
differences in $C$ or $\sigp$. Each quantity is a bivariate jet
$x=x_0+Cx_C+\sigp x_S+C\sigp x_{CS}$ with $C^2=\sigp^2=0$, on which a smooth
function acts as
\begin{align}
 f(x)&=f(x_0)+f'(x_0)\,\delta x+\tfrac12 f''(x_0)\,\delta x^2,
 \nonumber\\
 \delta x^2&=2C\sigp\,x_Cx_S ,
\end{align}
with $\delta x=x-x_0$. The turning-point solve of
Appendix~\ref{app:roots} and the quadratures of Sec.~\ref{sec:quadratures}
then return all four coefficients of an observable at once.

To avoid cancellations at the turning points we write $A=A_0\Phi$ and
$B=\Psi/A_0$, with $A_0=1-2M/r$, $\Phi=1-2C\alpha/(r+\alpha)$, and
$\Psi=1+2C\alpha(r-2M)/(r+\alpha)^2$, so that
\begin{align}
 \mathcal R&=\frac{\mathcal N+\sigp EL\,\gamma}{r^2\Phi\Psi},
 \qquad
 \mathcal N=r^2E^2-A\left(r^2+L^2\right),\nonumber\\
 \gamma&=\frac{2\Phi\left(1-3M/r\right)-(\Psi-1)}{\sqrt{\Phi\Psi}} .
\end{align}
The numerator vanishes at each turning point $r_i$ and is divided by
$r-r_i$ analytically; for the geodesic part,
\begin{align}
 \frac{\mathcal N(r)-\mathcal N(r_i)}{r-r_i}
 &=(r+r_i)\left[E^2-A(r)\right]-\left(r_i^2+L^2\right)\Delta A_i,
 \nonumber\\
 \Delta A_i&=\frac{2C\alpha\,A_0(r)}{(r+\alpha)(r_i+\alpha)}
 +\frac{2M\,\Phi(r_i)}{rr_i},
\end{align}
and the spin term is treated likewise. The integrand of
Eq.~\eqref{eq:regularized} is then analytic on $0\le\zeta\le\pi$ and is
integrated by Gauss--Legendre quadrature. The exact-metric remainders of
Eq.~\eqref{eq:remainders} use the full metric functions of
Eqs.~\eqref{eq:AB}--\eqref{eq:upsilon}.

For the relabelings of Sec.~\ref{sec:FE}, the inner root is a jet obtained
by chord iteration on $\mathcal R(r_3)=0$ from the Schwarzschild root
$r_{30}=2pM/(p-4M)$, exact after finitely many steps because the jet algebra
is nilpotent. Near the separatrix, Table~\ref{tab:gauges} and
Fig.~\ref{fig:sep} impose the gap conditions of Eqs.~\eqref{eq:FE1gap}
and~\eqref{eq:FE2def} exactly instead of using the linearized maps of
Eqs.~\eqref{eq:dpFE} and~\eqref{eq:FE2map}; the two approaches agree over
the domain of Fig.~\ref{fig:FE}. As checks, the closed forms of
Eqs.~\eqref{eq:pC} and~\eqref{eq:pCS} reproduce the numerical solution of
Eq.~\eqref{eq:implicit}, the relation \eqref{eq:FE1FE2} is satisfied, and
fits of the form $X_\infty+c/(\ln\delta^{-1}+c')$, suggested by
Eq.~\eqref{eq:Kasym}, recover the limits of Eq.~\eqref{eq:FE2lim}.

\bibliography{references}

\end{document}